\documentclass{aa}  

\usepackage{comment}
\usepackage{graphicx}
\usepackage{multirow}
\usepackage{lscape}
\usepackage{longtable}
\usepackage{dblfloatfix}
\usepackage[skip=2pt]{caption}
\usepackage{subcaption}
\usepackage{tablefootnote}
\usepackage{natbib}
\usepackage{afterpage}
\usepackage[varg]{txfonts}
\usepackage{multicol}
\usepackage{txfonts}
\usepackage{array}
\newcolumntype{L}[1]{>{\raggedright\arraybackslash}p{#1}}
\usepackage{xcolor}
\usepackage{placeins}
\usepackage{siunitx}
\usepackage{booktabs}

\usepackage{hyperref}
\usepackage{orcidlink}

\newcommand{\hii}{\mbox{H \textsc{ii}}}

\begin{document} 
   \title{ATLASGAL-selected massive clumps in the inner Galaxy}
   \subtitle{XII. Detection of multiply deuterated ammonia}

   \author{S.~Kumari\inst{1,2}\orcidlink{0009-0003-9016-2854}, A.~Karska\orcidlink{0000-0001-8913-925X}\inst{1,2,3}, F.~Wyrowski\inst{2}, A. Giannetti\inst{4}, J.\,S.\,Urquhart\orcidlink{0000-0002-1605-8050}\inst{5}, A.~M.~Jacob\inst{3,2,7}, T.~Pillai\inst{6}, P.~Schilke\inst{3,7}}

\institute{$^{1}$ Institute of Advanced Studies, Nicolaus Copernicus University in Torun, Wileńska 4, 87-100 Toruń, Poland \\
$^{2}$ Max-Planck-Institut für Radioastronomie, Auf dem Hügel 69, 53121 Bonn, Germany\\
$^{3}$  I. Physikalisches Institut, Universit\"at zu K\"oln, Z\"ulpicher Str. 77, D-50937 K\"oln, Germany\\
$^{4}$ INAF -Istituto di Radioastronomia, Via Gobetti 101, 40129 Bologna, Italy\\
$^{5}$ Centre for Astrophysics and Planetary Science, University of Kent, Canterbury CT2 7NH, UK\\
$^{6}$ Institute for Astrophysical Research, Boston University, 725 Commonwealth Avenue, 02215 Boston MA, USA\\
$^{7}$ Cluster of Excellence "Our Dynamic Universe" (DYNAVERSE)
}
\date{Received 29 Jul, 2026; accepted [Day][Month][Year]}
\titlerunning{Deuteration of ammonia in high-mass star-forming clumps}
\authorrunning{S.~Kumari et al., 2026}

  \abstract 
   {Detection of deuterated molecules toward significant samples of high-mass star-forming clumps opens up the opportunity to investigate their diagnostic value and to search for multiply deuterated species ($\mathrm{NHD_2}$ and $\mathrm{ND_3}$) to constrain the underlying chemistry.}
   {We aim to detect multiply deuterated ammonia and quantify the ammonia deuterium fractionation ($D_\mathrm{{frac}}$)  
   toward a representative sample of high-mass clumps in the inner Galaxy, and search for the trends with clump properties and evolutionary stages.} 
   {APEX FLASH$^+$ spectra of 16 high-mass clumps of various luminosities and evolutionary stages are studied in the ortho- and para- lines of $\mathrm{NH_2D}$ $\mathrm{1_{01}-0_{00}}$ at $\sim$333\,GHz, $\mathrm{NHD_2}$ $\mathrm{1_{11} - 0_{00}}$ at $\sim$335\,GHz, and the meta-  $\mathrm{ND_3}$ $\mathrm{1_{0} - 0_{0}}$ line at $\sim$309\,GHz. 
   Angular resolution at the line frequencies is $\sim$19$^{\prime\prime}$, corresponding to spatial scales in the range of 0.14 to 0.37\,pc.
   }
   {All sixteen targets show emission in both ortho- and para- $\mathrm{NH_2D}$, whereas four sources show additional ortho-$\mathrm{NHD_2}$ emission, and two show para- $\mathrm{NHD_2}$. In addition, all three deuterated isotopologues of ammonia including meta- $\mathrm{ND_3}$ line were detected for the first time toward one massive clump (G014.34$-$00.64). The column density ratio of $\mathrm{NH_2D}$ to archival $\mathrm{NH_3}$ ranges from 0.03 to 0.68, with highest values seen for protostellar/YSO clumps, and a sample mean of 0.22 $\pm$ 0.05. The mean ratio of $\mathrm{NHD_2 / NH_2D}$ of 0.148 $\pm$ 0.024 (three sources)
   and $\mathrm{ND_3 / NHD_2}$ of $0.011 \pm 0.005$  (single source) are comparable with those in low-mass star-forming regions. Among massive clumps, $D_\mathrm{{frac}}$ of $\mathrm{NH_3}$ shows no statistically significant correlation with luminosity-to-mass ratio, which traces their evolutionary stages.
   }
   {The detection of $\mathrm{NH_2D}$, $\mathrm{NHD_2}$, and  $\mathrm{ND_3}$ 
   provides new constraints for astrochemical models of massive clumps. However, the absence of a strong correlation between $D_\mathrm{_{frac}}$ of $\mathrm{NH_3}$ and the evolutionary stages indicates that the fractionation is sensitive to local physical conditions and should be used with caution as an evolutionary tracer in high-mass environments.}


   \maketitle

\section{Introduction}
High-mass stars ({$\geq$8$\mathrm{M_{\odot}}$}) play a fundamental role in shaping the physical and chemical evolution of galaxies through their feedback processes: injecting energy into the interstellar medium (ISM) and enriching it with metals \citep{Zinnecker_Yorke_2007}. Despite their importance, the formation of massive stars remains poorly understood \citep{Tan2014,Beuther_2025_review}. According to the initial mass function (IMF), massive stars are intrinsically rarer and at larger distances than their low-mass counterparts \citep{Kroupa2013}. 
In addition, they preferentially form in clusters \citep{Tan2006}, which further complicates their observational studies ( \citealt{Motte_2018}). While low-mass stars evolve through well-defined and relatively long-lived stages, the evolutionary phases of high-mass stars are short-lived and occur with the central protostar still deeply embedded within its dusty natal molecular cloud, making them particularly difficult to observe. To better understand high-mass star formation (HMSF) and its associated chemical complexity, deuterated molecules have been proposed as potential probes of different evolutionary stages (\citealt{Fontani_et_al_2011}, \citealt{Colzi_2018_DEU_GC}, \citealt{Rivilla_2020_deu}).

Deuterium chemistry is enhanced in the densest regions of molecular clouds, where dust grains effectively shield the gas from UV radiation, and molecular ionization is driven by low-energy cosmic rays (CRs, \citealt{gre15}). This partial ionization by penetrating CRs is crucial for both the dynamical and chemical evolution of the molecular cloud. Molecular hydrogen, $\mathrm{H_2}$, the most abundant molecule in a molecular cloud, gets ionized by CRs to form $\mathrm{H_2^{+}}$. It then readily reacts with another $\mathrm{H_2}$ molecule to produce $\mathrm{H_3^+}$ (\citealt{Watson_William}, \citealt{Caselli_2019} and references therein). Astrochemically, $\mathrm{H_3^+}$ plays an important role in interstellar chemistry by initiating the chain of ion-molecule reactions in the gas phase that leads to the production of complex molecular species, and is also one of the main tracers of the CR ionization rate in the translucent ISM \citep{Indriolo2007,Indriolo2012}. 
At temperatures below 15\,K, reactions between $\mathrm{H_3^+}$ and HD can occur (\citealt{Caselli_article_H3+}), resulting in the production of the deuterated form of $\mathrm{H_3^{+}}$, $\mathrm{H_2D^{+}}$ (see also \citealt{Roberts_Millar_Herbst_2003}, \citealt{Pillai_et_al_2007}): 
\vspace{0.1mm}
\begin{equation}
    \mathrm{H_{3}^{+}} + \mathrm{HD} \xrightarrow{} \mathrm{H_{2}D^{+}} + \mathrm{H_{2}} + \Delta\mathrm{E}
    \label{eq.1.3}
\end{equation}
The formation of $\mathrm{H_2D^{+}}$ marks the onset of deuterium fractionation, a process that drives the enrichment of deuterium in molecular species (\citealt{Millar_bennet_herbst_1989}, \citealt{Harju_et_al_2017}, \citealt{Alvarez_ion_trap_2026}). For example, $\mathrm{H_2D^+}$ reacts with $\mathrm{NH_3}$, forming $\mathrm{NH_3D^+}$ which subsequently dissociatively recombines with electrons to yield  $\mathrm{NH_2D}$. Deuteration requires cold ($T_\mathrm{kin}$$\sim10$  K), dense ($n(\mathrm{H_2})$$\sim$$10^{4}$ $\mathrm{cm^{-3}}$), and well-shielded conditions; therefore the abundance of deuterated species serves as a sensitive tracer of the physical and chemical properties of molecular clouds \citep{Caselli_2002_dfrac_low}.

At temperatures above 25\,K, abundant neutral species such as CO can destroy $\mathrm{H_{3}^{+}}$ and $\mathrm{H_{2}D^{+}}$ (\citealt{Roberts_Millar_Herbst_2003}). However, at lower temperatures ($\leq$ 20\,K)
CO remains frozen out onto dust grains, reducing the destruction rates (\citealt{Caselli_1999}, \citealt{Tafalla_et_al_2002}, \citealt{Giannetti}). The process of deuteration is also sensitive to the ortho-to-para ratio (OPR) of $\mathrm{H_{2}}$. Lower values of  $\mathrm{H_{2}}$ OPR ($\sim$$\mathrm{10^{-2}}-10^{-3}$; \citealt{Flower_et_al_2006}) promote deuterium enrichment \citep{Flower_Watt_1984}. In contrast, higher OPR values enhance the efficiency of the backward reaction (Eqn. \ref{eq.1.3}, see \citealt{Pagani_1992}), leading to the destruction of $\mathrm{H_{2}D^{+}}$.

\begin{table*}
\centering
\small
\setlength{\tabcolsep}{4pt}
\caption{Comparison of observed deuterated N-bearing species with literature}
\label{tab:comparison}
\renewcommand{\arraystretch}{1.3}
\begin{tabular}{L{2.6cm} L{1.3cm} L{3.2cm} L{6.2cm} L{3.4cm}}
\hline
Publication & Sample size & Evolutionary stages & Transitions & Facility \\
\hline
\hline
\multicolumn{5}{c}{High-mass star-forming regions (this work)} \\
\hline
Kumari et al. (2026) & 17 & Quiescent to UC \hii\
& o-$\mathrm{NH_2D}\,(\mathrm{1_{01}}-\mathrm{0_{00}})$, p-$\mathrm{NH_2D}\,(\mathrm{1_{01}}-\mathrm{0_{00}})$, o-$\mathrm{NHD_2}\,(\mathrm{1_{11}}-\mathrm{0_{00}})$, p-$\mathrm{NHD_2}\,(\mathrm{1_{11}}-\mathrm{0_{00}})$,  $\mathrm{ND_3}\,(\mathrm{1_{01}}-\mathrm{0_{00}})$
& APEX 12~m \\
\hline
\multicolumn{5}{c}{High-mass star-forming regions (literature)} \\
\hline
\citet{Fontani_et_al_2006} & 19 & Protostars
& $\mathrm{N_2H^{+}}$ (1-0), $\mathrm{N_2H^{+}}$ (3-2), $\mathrm{N_2D^{+}}$ (2-1), $\mathrm{N_2D^{+}}$ (3-2),  $\mathrm{DCO^{+}}$ (2-1)
& IRAM 30~m \\
\citet{Pillai_et_al_2007} & 32 & SCAMPs and IRDCs
& $\mathrm{NH_3}$ (1,1), $\mathrm{NH_3}$ (2,2), o-/p-$\mathrm{NH_2D}\,(\mathrm{1_{11}}-\mathrm{1_{01}})$, o-/p-$\mathrm{NHD_2}\,(\mathrm{1_{10}}-\mathrm{1_{01}})$
& IRAM 30~m, Effelsberg 100~m \\
\citet{Miettinen_2011} & 7 & IRDCs
& $\mathrm{DCO^{+}}$ (3-2), $\mathrm{N_2D^{+}}$ (3-2), $\mathrm{H^{13}CO^{+}}$ (3-2), $\mathrm{N_2H^{+}}$ (3-2)
& APEX 12~m \\
\citet{Fontani_et_al_2011} & 28 & HMSCs, HMPOs, and UC \hii\
& $\mathrm{N_2H^{+}}$ (1-0), $\mathrm{N_2H^{+}}$ (3-2), $\mathrm{N_2D^{+}}$ (2-1)
& IRAM 30~m \\
\citet{Fontani_et_al_2015} & 28 & HMSCs, HMPOs, and UC \hii\
& o-$\mathrm{NH_2D}\,(\mathrm{1_{11}}-\mathrm{1_{01}})$, p-$\mathrm{NH_2D}\,(\mathrm{1_{11}}-\mathrm{1_{01}})$, $\mathrm{CH_3OH}$, $\mathrm{CH_2DOH}$, $\mathrm{NH_3}$ (1,1), $\mathrm{NH_3}$ (2,2)
& IRAM 30~m, Green Bank Telescope (GBT) \\
\citet{Deuteration_Weinen_2021} & 992 & Quiescent to UC \hii\
& o-$\mathrm{NH_2D}\,(\mathrm{1_{11}}-\mathrm{1_{01}})$, p-$\mathrm{NH_2D}\,(\mathrm{1_{11}}-\mathrm{1_{01}})$
& IRAM 30~m, Mopra 22~m \\
\citet{Yuqiang_et_al_2022}& 50 & Galactic late-stage massive star forming regions
& o-$\mathrm{NH_2D}\,(\mathrm{1_{11}^{a}}-\mathrm{1_{01}^{s}})$
& IRAM 30~m \\
\hline
\multicolumn{5}{c}{Low-mass star-forming regions (literature)} \\
\hline
\citet{Roueff_et_al_2005} & 13 & Low-mass protostellar cores
& o-$\mathrm{NH_2D}\,(\mathrm{1_{11}}-\mathrm{1_{01}})$, p-$\mathrm{NH_2D}\,(\mathrm{1_{11}}-\mathrm{1_{01}})$, $\mathrm{NH_2D}\,(\mathrm{3_{22}}-\mathrm{3_{12}})$, o-$\mathrm{NHD_2}\,(\mathrm{1_{10}}-\mathrm{1_{01}})$, p-$\mathrm{NHD_2}\,(\mathrm{1_{10}}-\mathrm{1_{01}})$, $\mathrm{NHD_2}\,(\mathrm{2_{20}}-\mathrm{2_{11}})$,  $\mathrm{ND_3}\,(\mathrm{1_{01}}-\mathrm{0_{00}})$
& IRAM 30~m, Arecibo, CSO 10~m \\
\hline
\end{tabular}
\tablefoot{SCAMPS refer to SCUBA Massive Pre/Protocluster cores, IRDCs to Infrared Dark Clouds, HMSC to High-mass Starless Cores, HMPO toHigh-mass Protostellar Objects, and UC \hii: Ultra Compact \hii\ region.}
\end{table*}

\begin{table*}[ht!]
\caption{Summary of the deuterated ammonia line properties}  
\label{tab:Deuterated_ammonia_transitions}
\centering
\begin{tabular}{lcccccc}
\toprule
Species & Transition & Freq. (GHz) &
$E_\mathrm{u}$ (K) &
$A_\mathrm{ul}$ (s$^{-1}$) &
Hyperfine structure (velocity shift, relative strength) \\
\midrule

o-NH$_2$D &
1$_{01}$--0$_{00}$ &
332.781 &
16.6 &
$8.14\times10^{-6}$ &

\begin{tabular}[t]{@{}l@{}}
332.7809 (+0.783 km\,s$^{-1}$, $S_\mathrm{rel}=1$)\\
332.7817 (ref freq., $S_\mathrm{rel}=5$)\\
332.7823 ($-0.498$ km\,s$^{-1}$, $S_\mathrm{rel}=3$)
\end{tabular}
\\

p-NH$_2$D &
1$_{01}$--0$_{00}$ &
332.822 &
16.0 &
$7.60\times10^{-6}$ &
\begin{tabular}[t]{@{}l@{}}
332.8216 (+0.784 km\,s$^{-1}$, $S_\mathrm{rel}=1$)\\
332.8225 (ref freq., $S_\mathrm{rel}=5$)\\
332.8230 ($-0.499$ km\,s$^{-1}$, $S_\mathrm{rel}=3$)
\end{tabular}
\\

\midrule

o-NHD$_2$ &
1$_{11}$--0$_{00}$ &
335.513 &
16.1 &
$1.29\times10^{-5}$ &
\begin{tabular}[t]{@{}l@{}}
335.5129 (+0.724 km\,s$^{-1}$, $S_\mathrm{rel}=1$)\\
335.5137 (ref freq., $S_\mathrm{rel}=5$)\\
335.5142 ($-0.483$ km\,s$^{-1}$, $S_\mathrm{rel}=3$)
\end{tabular}
\\

p-NHD$_2$ &
1$_{11}$--0$_{00}$ &
335.446 &
16.3 &
$1.47\times10^{-5}$ &
\begin{tabular}[t]{@{}l@{}}
335.4454 (+0.720 km\,s$^{-1}$, $S_\mathrm{rel}=1$)\\
335.4462 (ref freq., $S_\mathrm{rel}=5$)\\
335.4468 ($-0.480$ km\,s$^{-1}$, $S_\mathrm{rel}=3$)
\end{tabular}
\\

\midrule

m-ND$_3$ &
1$_0$--0$_0$ &
309.909 &
14.9 &
$2.59\times10^{-4}$ &
\begin{tabular}[t]{@{}l@{}}
309.9085 (+1.190 km\,s$^{-1}$, $S_\mathrm{rel}=3$)\\
309.9097 (ref freq., $S_\mathrm{rel}=5$)\\
309.9115 ($-1.780$ km\,s$^{-1}$, $S_\mathrm{rel}=1$)
\end{tabular}
\\

\bottomrule
\end{tabular}

\tablefoot{Molecular data adopted from the Cologne Database for Molecular Spectroscopy \citep{CDMS_A}. The spectroscopic data are based on laboratory measurements by \citet{De_lucia_helminger_NH2D_ml_spec}, \citet{Cohen_Pickett_NH2D_mol_spec}, and \citet{Fusina_dilonardo_NH2D_mol_spec} for $\mathrm{NH_2D}$, by \citet{Weiss_Strangberg_NHD2_mol_spec} and \citet{Fusina_dilonardo_NH2D_mol_spec} for $\mathrm{NHD_2}$, and by \citet{Helminger_ND3_mol_spec} and \citet{Helminger_walter_ND3_mol_spec} for $\mathrm{ND_3}$. Frequencies are rest frequencies. Hyperfine frequencies are listed together with their velocity offsets relative to the strongest hyperfine component and their relative strengths.}
\end{table*}

The deuterium fractionation of NH$_3$ and other N-bearing species, i.e. the ratio of the total column density of the deuterated form of a species to its hydrogenated counterpart ($D_\mathrm{{frac}}$), has been proposed as a chemical clock for low-mass protostars (\citealt{Fontani_et_al_2011} and references therein). Similarly, the deuteration of N-bearing molecules has been studied towards high-mass star-forming clumps \citep{Fontani_et_al_2006,Pillai_et_al_2007,Pillai_et_al_2011, Miettinen_2011}. A high degree of deuteration ($\mathrm{N_2D^+}$/$\mathrm{N_2H^+}$ $\sim$0.3) was estimated towards the least evolved, high-mass starless cores by \citet{Fontani_et_al_2011}. In contrast, lower values ($\mathrm{N_2D^+}$/$\mathrm{N_2H^+}$ $\sim$0.04) were observed in more evolved high-mass protostellar objects (HMPO) and ultra-compact \hii\ regions (UC \hii\ ), which was interpreted as a consequence of rising temperatures as the central protostar forms and evolves (\citealt{Fontani_et_al_2011}). 
However, $\mathrm{N_2D^+}$ traces only gas-phase deuteration pathways. As such, it is not well suited as an universal evolutionary tracer across all stages of high-mass star formation. Deuterated species of molecules, forming through both gas-phase and grain-surface reactions (e.g. $\mathrm{H_2CO}$; \citealt{Zahorecz_h2co_2021}), are better positioned to track deuterium chemistry across the full evolutionary sequence. \citealt{Zahorecz_h2co_2021} studied 11 high-mass star-forming regions using APEX 12~m in rotational lines $J$ = 3$-$2 of HDCO and $\mathrm{D_2CO}$. They found the deuteration fraction in $\mathrm{H_2CO}$ dropped by an order of magnitude going from HMPOs to more evolved UC \hii\ regions. Like formaldehyde, $\mathrm{NH_3}$ and its deuterated isotopologues can also be produced both in the gas phase and on grain surfaces. While singly-deuterated ammonia ($\mathrm{NH_2D}$) has been detected in high-mass star-forming regions across evolutionary stages, the detection of multiply deuterated species of NH$_3$ has never been reported. In contrast, all three deuterated forms ($\mathrm{NH_2D}$, $\mathrm{NHD_2}$, and $\mathrm{ND_3}$) have been detected in low-mass dense cores \citep{Roueff_et_al_2005}. Therefore, to assess the diagnostic potential of deuterated species in the high-mass regime, particularly deuterated ammonia, and to improve our understanding of deuterium chemistry, it is essential to study massive clumps across a range of evolutionary stages.

The most well characterised unbiased catalogue of high-mass star-forming clumps was provided by the APEX\footnote{This publication is based on data acquired with the Atacama Pathfinder EXperiment (APEX). APEX is a collaboration between the Max-Planck-Institut fur Radioastronomie, the European Southern Observatory, and the Onsala Space Observatory.} Telescope Large Area Survey of the Galaxy (ATLASGAL; \citealt{ATLASGAL-first}), which 
covered $\sim$420 square degrees of the inner Galactic plane, at 870\,$\mu$m. The main goal of the survey was to identify a large sample of massive star-forming clumps including the earliest evolutionary stages. The dense clumps identified in the survey subsequently formed the basis for follow-up studies targeting these sources in molecular line emission. The ATLASGAL catalogue consists of $\sim$10 000 compact sources \citep{contreras2013, urquhart2014_csc}, and based on the characterisation of their spectral energy distributions, provides the classification of $\sim$5000 high-mass star-forming regions into quiescent, protostellar, young stellar object (YSO), or ultra compact \hii\ regions (UC \hii\ ). The quiescent stage represents the earliest stage of massive-star formation, with the majority of sources lacking an embedded point-like source in the 70\,$\mu$m dust maps obtained from the Herschel infrared Galactic Plane Survey (Hi-Gal, \citealt{HiGAL}). In the protostellar stage the source is clearly detected in 70\,$\mu$m, but remains below the detection limits in mid-infrared (MIR) wavelengths. The YSO phase is characterized by a bright compact emission at 8 and 24\,$\mu$m;  these clumps are sites of star-forming activity and might show signs of infall (\citealt{Wyrowski_et_al_2016}) and outflows (\citealt{Outflows_ATLASGAL}). UC \hii\ regions are characterized by strong MIR and radio continuum emission; the star emits UV radiation forming a compact region of \hii\ emission.

\citet{Deuteration_Weinen_2021} observed ATLASGAL subsamples with IRAM 30~m and Mopra 22~m, in two unbiased spectral-line follow-up surveys. Ortho- and para- lines of $\mathrm{NH_2D}$ at 86\,GHz ($\mathrm{1_{11}^s}$–$\mathrm{1_{01}^a}$) and 110\,GHz ($\mathrm{1_{11}^a}$–$\mathrm{1_{01}^s}$) were detected toward 390 and 65 ATLASGAL clumps, respectively. They measured a high degree of $\mathrm{NH_3}$ deuteration in high-mass clumps (column density ratio $\mathrm{NH_2D}$/$\mathrm{NH_3}_{(1,1)}$ $\leq$ 1.6), but found no correlation with the evolutionary stages of the clumps. However, it was concluded that the column density ratio $\mathrm{NH_2D / NH_3}$ peaks during the mid-IR weak/bright phase, which corresponds to the Protostellar/YSO stages in the ATLASGAL clump catalogue \citep{Urquhart_2022}. 

In this paper, we present APEX 12~m observations of the ground-state lines of $\mathrm{NH_2D}$, $\mathrm{NHD_2}$, and $\mathrm{ND_3}$ toward 16 targets selected from the \cite{Deuteration_Weinen_2021} sample  based on the strongest emission detected in ortho-$\mathrm{NH_2D}$ ($\mathrm{1_{11}^s}$–$\mathrm{1_{01}^a}$) emission.
Our study targets all three deuterated forms of $\mathrm{NH_3}$ and we aim to detect double and triple deuterated $\mathrm{NH_3}$, quantify the $D_\mathrm{frac}$ and OPR, and connect them with the physical properties and evolutionary stages of high-mass clumps. As summarized in Table~\ref{tab:comparison}, multiply deuterated ammonia has so far been detected only in low-mass dense cores \citep{Roueff_et_al_2005}, while searches in high-mass regions have not yielded detections \citep{Pillai_et_al_2007}. 

The paper is structured as follows: In Section \ref{observations}, we describe the APEX 12~m sub-mm observations of our targets. In Section \ref{result and analysis}, we describe the detection rates of deuterated ammonia lines and determine the respective column densities, OPRs, and column density ratios. In Section \ref{discussion}, we discuss trends in $\mathrm{NH_3}$ deuteration with clump properties, place them in context of other high-mass clumps and low-mass protostars, and report on multiply deuterated species. Section \ref{conclusion} summarizes the main conclusions of this study.

\begin{table*}
    \caption{Source catalogue}
    \label{tab:physical_parameters}
    \centering
    \begin{tabular}{cllclcccc}
        \toprule
        {No.}&{Source} & {ATLASGAL name} & {Stage} & {RA(J2000)} & {DEC(J2000)} & {Distance} & {log $\frac{L_{\text{bol}}}{L_{\odot}}$ } & {log $\frac{M}{M_{\odot}}$} \\
         & & & & $(\rm ^{h}\ ^{m}\ ^{s})$ & $(\rm ^{\circ}\ ^{'}\ ^{''})$ & (kpc) &  &  \\  
        \midrule
        1 &G012.50$-$00.22& AGAL012.496$-$00.222 & Quiescent    & 18 13 41.46 & $-$18 12 35.6 & 2.60 & 2.19 & 2.66 \\
        2 &G013.18+00.06& AGAL013.178+00.059  & UC \hii\     & 18 14 00.98 & $-$17 28 40.8 & 2.60 & 3.92 & 2.56 \\
        3 &G014.11$-$00.57& AGAL014.114$-$00.574  & YSO          & 18 18 13.32 & $-$16 57 19.5 & 1.50 & 3.49 & 2.54 \\
        4 &G014.23$-$00.51& AGAL014.227$-$00.511  & YSO          & 18 18 12.56 & $-$16 49 35.5 & 1.50 & 3.17 & 2.86 \\
        5 &G014.33$-$00.64& AGAL014.331$-$00.644  & UC \hii\     & 18 18 54.48 & $-$16 47 50.1 & 1.50 & 3.75 & 2.85 \\
        6 &G014.49$-$00.14& AGAL014.492$-$00.139  & Quiescent    & 18 17 22.03 & $-$16 24 59.8 & 3.10 & 2.88 & 3.28 \\
        7 &G014.63$-$00.58& AGAL014.632$-$00.577  & UC \hii\     & 18 19 15.09 & $-$16 30 00.0 & 1.50 & 3.43 & 2.40 \\
        8 &G015.72$-$00.59& AGAL015.718$-$00.594  & Protostellar & 18 21 26.80 & $-$15 33 09.4 & 1.80 & 1.50 & 2.23 \\
        9 &G018.61$-$00.07& AGAL018.606$-$00.074  & Protostellar & 18 25 08.37 & $-$12 45 24.9 & 3.40 & 2.77 & 2.94 \\
        10 &G018.89$-$00.47& AGAL018.888$-$00.474  & Protostellar & 18 27 07.58 & $-$12 41 39.9 & 4.00 & 3.51 & 3.45 \\
        11 &G019.89$-$00.53& AGAL019.882$-$00.534  & YSO          & 18 29 14.49 & $-$11 50 25.8 & 3.30 & 4.08 & 2.90 \\
        12&G035.13$-$00.74& AGAL035.132$-$00.744  & YSO          & 18 58 06.50 & +01 37 09.8 & 2.20 & 3.38 & 2.67 \\
        13&G316.76$-$00.01& AGAL316.764$-$00.012  & Protostellar & 14 44 57.11 & $-$59 48 01.2 & 2.50 & 3.51 & 3.04 \\
        14&G351.57+00.76& AGAL351.571+00.762  & Quiescent    & 17 20 51.03 & $-$35 35 23.2 & 1.30 & 2.63 & 2.20 \\
        15&G353.41$-$00.36& AGAL353.409$-$00.361  & UC \hii\     & 17 30 26.84 & $-$34 41 50.6 & 3.10 & 5.08 & 3.53 \\
        16&G354.94$-$00.54& AGAL354.944$-$00.537  & Quiescent    & 17 35 12.03 & $-$33 30 28.9 & 1.40 & 2.68 & 2.15 \\
        \bottomrule
    \end{tabular}
\end{table*}

\section{Observations} \label{observations} 

The ground-state lines of deuterated ammonia were observed using the APEX 12~m sub-mm telescope (\citealt{Gusten_APEX_2006}). The rotational transitions of the three deuterated species of $\mathrm{NH_{3}}$ are summarized in Table \ref{tab:Deuterated_ammonia_transitions} along with the spectroscopic properties of each of the transitions.
The upgraded version of the First Light APEX Submillimeter Heterodyne instrument (FLASH; \citealt{flash}), FLASH+ has two frequency channels that observe simultaneously in the 345\,GHz and 460\,GHz atmospheric windows. The centers of the 4\,GHz bandwidths covered in the lower and upper sideband are separated by 12\,GHz. The receivers were connected to Max Planck Institute for Radioastronomy (MPIfR) Fast Fourier Transform Spectrometers (XFITS, \citealt{XFITS}) with a spectral resolution of $\sim$0.03\,km $\mathrm{s^{-1}}$. The sky subtraction was performed by position switching, with relative reference positions 10 arcmin east of the sources in right ascension. APEX has a beam-size (FWHM) of 20$^{\prime\prime}$ in the frequency range 310-330\,GHz. The target sample was observed in 2016 and 2018, with project numbers M0024-97, and M9517A-101 respectively. The system temperature was in the range 180-300\,K during the observations. The total integration time for each source was in the range 13-87 minutes. In addition, we observed one off-position (RA 18$^{\rm h}$18$^{\rm m}$54\fs96, Dec $-$16\degr47\farcm19\farcs6), further referred to as G014.34$-$00.64, where bright deuterated ammonia was detected during the observations.

\section{Results and analysis} \label{result and analysis}
In the following section, we present the detected lines of deuterated ammonia, procedure for spectral line fitting and the derived line parameters, and the estimated properties. All sources exhibit emission in the NH$_2$D transition at
$\sim$333 GHz, while a smaller subsample also shows detections of NHD$_2$ and ND$_3$.

\subsection{Detections and data reduction}
\begin{figure*}[htbp]
\centering
 \includegraphics[width=18cm]{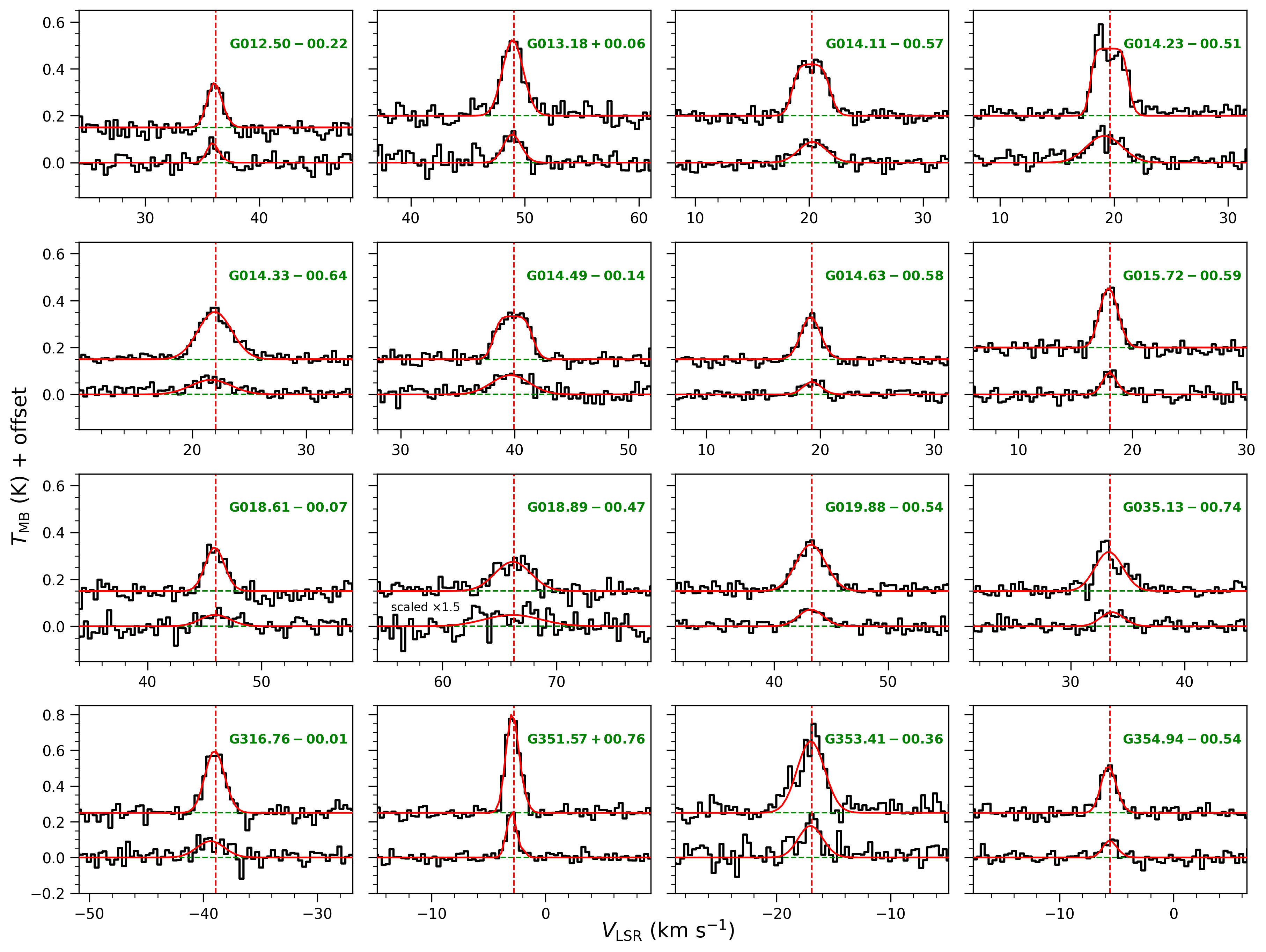}
\caption{Ortho- and para- $\mathrm{NH_2D}$ spectra for 16 sources of the sample. The baseline-subtracted spectra of ortho- $\mathrm{NH_2D}$ are shifted vertically with respect to the para-$\mathrm{NH_2D}$ spectra for clarity. The hfs fits are overlaid in red. The vertical red dashed line denotes the $\mathrm{V_{LSR}}$ of each source from hfs fit on deuterated ammonia profiles.}
\label{fig: 4_by_4_grid}
\end{figure*}

Both ortho- and para-  $\mathrm{NH_2D}$ were detected in all sixteen sources in the sample. Ortho-$\mathrm{NHD_2}$ emission was identified in four sources covering the four evolutionary stages of the selected sample -- G015.72$-$00.59 (protostellar), G351.57+0.76 (quiescent), G014.23$-$00.51 (young stellar object), and G014.63$-$00.58 (UC \hii\ ). Para-$\mathrm{NHD_2}$ was detected in two of these sources:  G015.72$-$00.59 and G351.57+00.76. 
To our knowledge, this represents the first detection of doubly deuterated ammonia, $\mathrm{NHD_2}$, in the high-mass star-forming regime.

\begin{figure}[htbp]
  \begin{center}
    \includegraphics[width=0.5\textwidth]{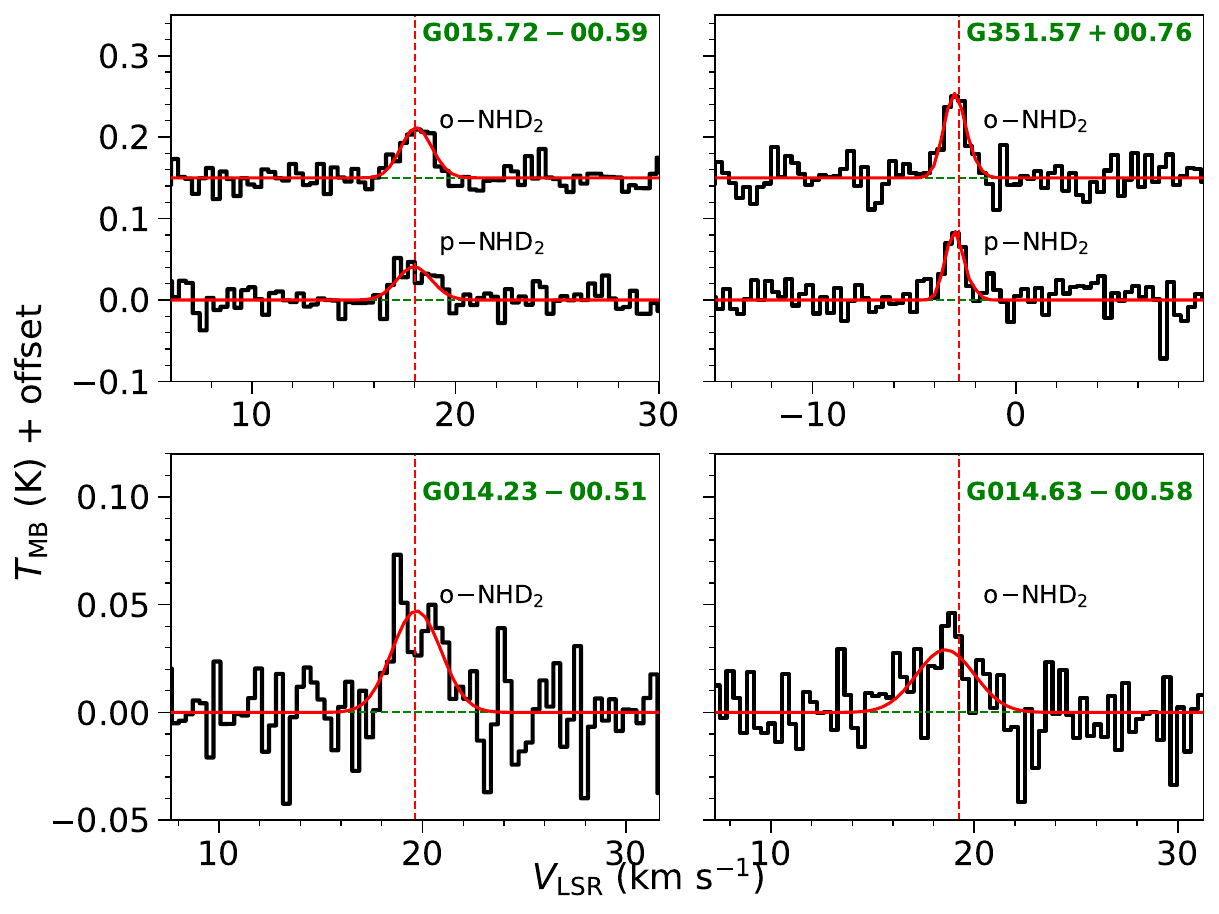}
  \end{center}
  \caption{\label{fig:nhd2_2by2} Line profiles of $\mathrm{NHD_2}$ for the 4 detections, with ortho- being detected in all 4, and para- in 2. The hfs fits are overlaid in red. The vertical red dashed line denotes the $\mathrm{V_{LSR}}$ of each source.}
\end{figure}

Figures \ref{fig: 4_by_4_grid} and \ref{fig:nhd2_2by2} show the  $\mathrm{NH_2D}$ and $\mathrm{NHD_2}$ spectra of the sources with line detections, respectively. The hyperfine structure splitting of the deuterated molecules, induced by the non-zero spin of the $\mathrm{^{14}N}$ (I = 1) nucleus, was unresolved in $\mathrm{NH_2D}$ and $\mathrm{NHD_2}$ lines at $\sim$333 GHz and $\sim$335 GHz, all targets. The spin symmetry species of a molecule are determined by the transformation of the nuclear spin wave function under symmetry operations, like the interchange of identical nuclei. In case of only three spin modifications, the species with the largest nuclear spin statistical weight is called $ortho$, the one with the lowest weight is called $para$, and if there is a third one, it is called $meta$. For example, for a molecule like $\mathrm{NH_2D}$, 3 spin combinations yield $A$ symmetry, that is, the spin wavefunction does not change when the two H atoms are swapped. Each of these combinations results in a total spin of I = 1, thus called $ortho$. 1 combination forms $B$ symmetry, that is, the spin wavefunction changes when the two H atoms are inter-changed, resulting in a total spin of I = 0, thus called $para$.\\
The spectral line reduction was carried out using the GILDAS/CLASS software and included baseline subtraction, typically with a first order polynomial fit, with velocity windows around the signal excluded from the correction. To go from default $T_\mathrm{a}^*$ (antenna temperature) on the y-axis to $T_\mathrm{mb}$ (main beam temperature), a correction for beam efficiency was performed using $\eta_\mathrm{mb}$ of 0.64. A hyperfine structure fitting with the method hfs procedure of GILDAS/CLASS was performed on both ortho- and para- species of the molecules, taking into account three hyperfine components (see Table \ref{tab:Deuterated_ammonia_transitions}). Since the hyperfine components were unresolved, the optical depth, $\tau$, could not be constrained with the fit, and was hence fixed to 0.1, assuming optically thin emission. 
The fit provided the radial velocity, $v_\mathrm{LSR}$ and the line width, $\Delta$v, at the full width at half maximum of the line profile with their errors as the formal fit errors from CLASS. The integrated line intensity was calculated by integrating the area under the curve, with $T_\mathrm{mb}$dv($\mathrm{v_1}$,$\mathrm{v_2}$) in GILDAS/CLASS, where $T_\mathrm{mb}$ is the main beam temperature, $\mathrm{v_1}$ and $\mathrm{v_2}$ give the velocity range, within a velocity interval, and the error on the integrated line intensity was calculated as $\sigma\sqrt{n\,\delta v\,\Delta v}$, where $\sigma$ is the root mean square noise computed with the baseline fit, $\delta v$ is the pre-smoothing channel width, $\Delta v$ is the width of the integration window, and $n$ is the smoothing width applied to the spectra prior to baseline fitting. The spectral data of $\mathrm{NHD_2}$ and $\mathrm{ND_3}$ were reduced similarly.

Four sources show potential self-absorption features in ortho- and para- $\mathrm{NH_2D}$ (G014.11$-$00.57, G014.23$-$00.51, G018.89$-$00.47,  G035.13$-$00.74),  and one in ortho- $\mathrm{NHD_2}$ (G014.23$-$00.51). Similar profile deviations from the symmetric hyperfine pattern are also seen in NH$_2$D in a few sources of \citet{Fontani_et_al_2015} (e.g.\ G028--C1, I20293--MM1), where the lines were fitted with a single hyperfine-structure profile. We rule out self-absorption for the source G014.23$-$00.51, as the same feature at the same velocity is seen in all three line profiles (ortho-/para-$\mathrm{NH_2D}$ and ortho-$\mathrm{NHD_2}$), and hence is treated as a case of two emission components at different velocities.
For the other three sources, we check for similar line features in an optically thicker tracer, $\mathrm{NH_3}$ (\citealt{Weinen_et_al_2012}). We see similar opacity features in the main component of all three transitions of $\mathrm{NH_3}_{(1,1)}$, $\mathrm{NH_3}_{(2,2)}$, $\mathrm{NH_3}_{(3,3)}$, and also in the less opaque satellite hyperfine components of $\mathrm{NH_3}_{(1,1)}$, in two of the sources: G018.89$-$00.47 and G035.13$-$00.74.
The weaker satellite hyperfine components of NH$_3$\,(1,1) are less opaque than the main component and are therefore more informative, but a dip in them can still be either an opacity feature or by multiple velocity components. The NH$_3$ spectra also have a larger beam ($\sim$40$''$) than our NH$_2$D observations ($\sim$20$''$), so we compare the velocities and shapes of the profiles rather than their intensities. Although no such feature is seen in NH$_3$ for G014.11$-$00.57, the dip in its NH$_2$D profiles cannot be attributed to multiple velocity components either, so we cannot rule out self-absorption. Since in this work the column density is determined from the integral of the line (see section \ref{column density determination}), for these four sources they should be treated conservatively as underestimated.

The line width varies across the evolutionary stages, with mean $\Delta v$ of $1.36\pm0.31$\,km\,s$^{-1}$ for quiescent clumps, $2.13\pm0.94$\,km\,s$^{-1}$ for protostellar clumps, $2.19\pm0.69$ km s$^{-1}$ for YSO clumps, and $2.42\pm0.70$\,km\,s$^{-1}$ for UC \hii\ regions. The line profiles do not show outflow wings in deuterated ammonia in agreement with $^{13}$CO 2-1 line profiles as seen in \citet{Gianetti_ATLASGAL_CO}. The two hyperfine components on either side of the main central component have a velocity shift of 0.78 and $-$0.50\,km\,$\mathrm{s^{-1}}$ for $\mathrm{NH_2D}$ and 0.72 and $-$0.48\,km\,$\mathrm{s^{-1}}$ for $\mathrm{NHD_2}$, respectively. As the line width of G015.72$-$0.59 is 1.47 and 1.57\,km\,$\mathrm{s^{-1}}$ for $\mathrm{NH_2D}$ and $\mathrm{NHD_2}$ respectively, these components are blended and thus unresolved.

\begin{figure}[!tb]
  \begin{center}
    \includegraphics[height=13cm]{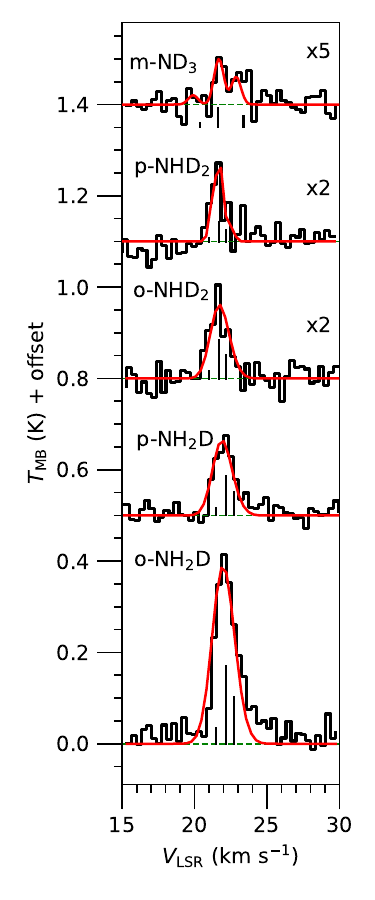}
  \end{center}
  \vspace{-0.5cm}
  \caption{\label{fig:deuterated_ammonia_all_spectra_stacked} Line profiles of $\mathrm{NH_2D}$ and $\mathrm{NHD_2}$, and $\mathrm{m-ND_3}$ toward G014.34$-$0.64. Relative strength and position of the hyperfine components are indicated as vertical lines according to their respective strengths. The hfs fits are overlaid in red.}
\end{figure}

\subsection{G014.34$-$00.64: Multiply deuterated ammonia}

G014.34$-$00.64 was discovered serendipitously to the north of the filamentary extension linked to the UC \hii\ region, G014.33$-$00.64, and is the source with detections of all three deuterated ammonia isotopologues. While this position is characterized by weak submillimeter dust emission, the $\mathrm{NH_2D}$ emission is significant and peaks at this point, suggesting the presence of another massive clump at an even earlier evolutionary stage (Appendix \ref{NH_2D_in_G14.34}). 
Strong $\mathrm{NHD_2}$ emission is also observed, and $\mathrm{ND_3}$ is detected exclusively toward this source. However, since this source is not in the ATLASGAL catalogue, the classification, evolutionary stage, and other source properties are unavailable, and require further observations. With no $\mathrm{NH_3}$ observations available for the target position, the ammonia deuterium fractionation with the main isotopologue ($\mathrm{NH_2D}$/$\mathrm{NH_3}$) could not be derived at this position. 

Figure \ref{fig:deuterated_ammonia_all_spectra_stacked} presents the line profiles of $\mathrm{NH_2D}$, $\mathrm{NHD_2}$, and $\mathrm{ND_3}$, as detected towards G014.34$-$00.64. For $\mathrm{ND_3}$, the velocity shifts of the satellite components are 1.20 and 1.80\,km\,$\mathrm{s^{-1}}$ respectively, which for a line width of 1.15\,km\,$\mathrm{s^{-1}}$, partly resolved the hyperfine structure. However, a hyperfine structure fitting performed on CLASS failed to constrain the optical depth because the satellites are not detected and are within the noise. The rms noise of the spectra in Figure \ref{fig:deuterated_ammonia_all_spectra_stacked}, measured in line-free channels, is 16.2, 17.7, 12.7 and 14.3 mK (at 0.3\,km $\mathrm{s^{-1}}$ resolution) for ortho- $\mathrm{NH_2D}$, para- $\mathrm{NH_2D}$, ortho- $\mathrm{NHD_2}$ and para- $\mathrm{NHD_2}$, respectively, and 6.0 mK (at 0.1\,km $\mathrm{s^{-1}}$ resolution) for meta- $\mathrm{ND_3}$. The corresponding peak signal-to-noise ratios (SNR) are 25.7, 9.9, 8.1, 6.0 and 3.5. The line width of $\mathrm{NH_2D}$ toward G014.34$-$00.64 ($\Delta v = 1.57$\,km\,s$^{-1}$) 
is among the smallest widths in the sample, comparable to the quiescent sources 
G351.57+00.76 ($\Delta v = 1.08$\,km\,s$^{-1}$) and G354.94$-$00.54 
($\Delta v = 1.29$\,km\,s$^{-1}$), and significantly narrower than the YSO and 
UC~\hii\ sources. This is consistent with a dynamically quiescent, early 
evolutionary stage with little turbulent or thermal broadening driven by an internal 
heating source.

\subsection{Derivation of column density}\label{column density determination}

The column density of a molecule in a cloud can be derived directly from its spectroscopic observations by measuring the integrated line intensity of the transition. We calculated the level-specific column densities, $N_{u}$, of the ortho- and para-$\mathrm{NH_2D}$, $\mathrm{NHD_2}$, and meta-$\mathrm{ND_3}$ lines 
following \cite{Mangum&Shirley}:

\begin{equation}
     N_{u} = \frac{8 \pi \nu^{3}}{A_{ul}c^3}\bigg[\exp \bigg({\frac{h\nu}{kT_\mathrm{rot}}} \bigg) -1  \bigg]^{-1} \int \mathrm{\tau_{\nu}d\nu}
     \label{Upper_lvl_N_u_with_tau}
\end{equation}

In the optically thin limit ($\tau \ll 1$), and assuming a beam filling factor of unity, the main-beam temperature is related to the optical depth by $T_\mathrm{mb} = \left[J(T_\mathrm{rot}) - J(T_\mathrm{bg})\right]\tau_\nu$, so that
\begin{equation}
     \int \tau_{\nu}\,\mathrm{d}\nu = \frac{1}{J(T_\mathrm{rot}) - J(T_\mathrm{bg})}\int T_\mathrm{mb}\,\mathrm{d}\nu ,
     \label{tau_to_Tmb}
\end{equation}
where
\begin{equation}
     J(T) = \frac{h\nu/k}{\exp\left(h\nu/kT\right) - 1}
\end{equation}
is the Planck-corrected (Rayleigh-Jeans equivalent) temperature. Since we integrated the spectra over the relevant velocity range, the line integral in frequency is obtained from $\mathrm{d}\nu = (\nu/c)\,\mathrm{d}v$, i.e.\ $\int T_\mathrm{mb}\,\mathrm{d}\nu = (\nu/c)\int T_\mathrm{mb}\,\mathrm{d}v$. Substituting into Eq.~\ref{Upper_lvl_N_u_with_tau} gives

\begin{equation}
     N_{u} = \frac{8 \pi \nu^{3}}{A_{ul}c^3}\bigg[\exp \bigg({\frac{h\nu}{kT_\mathrm{rot}}} \bigg) -1  \bigg]^{-1}  \frac{1}{J(T_\mathrm{rot}) - J(T_\mathrm{bg})}\int \mathrm{T_{mb}d\nu}
     \label{Upper level column density with line intensity}
\end{equation}
where $\int \mathrm{T_{mb}d\nu}$ is the integrated line intensity, $\nu$ is the frequency, $A_{ul}$ is the Einstein A coefficient, $T_\mathrm{rot}$ the rotational temperature, and $T_\mathrm{bg}$ is the background temperature taken to be 2.73\,K.
Assuming the Local Thermodynamic Equilibrium (LTE), the  total column density, $N_\mathrm{tot}$, is then:
\begin{equation}
    \ln{\frac{N_\mathrm{{u}}}{g_\mathrm{{u}}}} = \ln{\frac{N_\mathrm{{tot}}}{{Q(T_\mathrm{rot}})}} - \frac{E_\mathrm{u}}{kT_\mathrm{rot}}
    \label{N_tot from N_u}
\end{equation}
where $g_u$ is the upper level degeneracy and $Q_\mathrm{rot}$ is the rotational partition function. The column densities for ortho-$\mathrm{NH_2D}$ and para-$\mathrm{NH_2D}$ at $\sim$ 333 GHz were calculated using the $A_\mathrm{{ul}}$ and ${E}_u$ values from Table \ref{tab:Deuterated_ammonia_transitions},
and $\mathrm{NH_3}$ $T_\mathrm{rot}$ from Table \ref{tab:physical_parameters}. For sources without $\mathrm{NH_3}$ $T_\mathrm{rot}$, a mean temperature of 18\,K was adopted. 
The rotational partition function $Q_\mathrm{rot}$ at individual $\mathrm{NH_3}$ $T_\mathrm{rot}$ was derived from a power law fit performed on partition functions at different rotational temperatures ranging from 9-300\,K. The  Q values were taken from the Cologne Database for Molecular Spectroscopy \mbox{(CDMS \footnote{https://cdms.astro.uni-koeln.de})}, for which the spin-weight factor of 3 was taken into account.

The hyperfine structure fit performed on the partially resolved hyperfine components of $\mathrm{m-ND_3}$ could not constrain the optical depth well, hence the column density for the transition was also calculated using the integrated line intensity. Appendix \ref{Appendix A} presents the line parameters, integrated line intensity, upper level column density, and total column density values for the molecular species. The quiescent clumps yield ortho-$\mathrm{NH_2D}$ $\langle$ $N_u$ $\rangle$ = $(12.9 \pm 5.9)$ $\times$ $10^{12}$~cm$^{-2}$, 
the protostellar clumps give $(11.2 \pm 3.2) \times 10^{12}$~cm$^{-2}$, 
the YSO clumps give $(21.7 \pm 4.0) \times 10^{12}$~cm$^{-2}$, and the 
UC~\hii\ sources give $(23.3 \pm 10.2) \times 10^{12}$~cm$^{-2}$. The quoted uncertainties represent the standard deviation across sources within each stage. While $N\mathrm{_u}$ does increase from quiescent and protostellar toward YSO and UC~\hii\ stages, we see a large source-to-source scatter, particularly among UC~\hii\ sources.

\subsection{Trends with clump properties and their evolutionary stages}

\begin{table}
    \caption{Gas and dust temperatures of the targets}
    \label{tab:temperatures}
    \centering
    \begin{tabular}{llccc}
        \toprule
        {Source} & {Stage} & $T_{\rm dust}$ & $T_{\rm rot}$ & $T_{\rm kin}$ \\
         & & (K) & (K) & (K) \\  
        \midrule
        G012.50$-$00.22 & Quiescent    & 13.0 & 14.3 (0.7) & 16.0 (0.9) \\
        G013.18+00.06   & UC \hii\     & 19.2 & 19.1 (1.0) & 23.3 (1.7) \\
        G014.11$-$00.57 & YSO          & 15.8 & 16.9 (0.8) & 19.7 (1.2) \\
        G014.23$-$00.51 & YSO          & 17.2 & 17.9 (0.7) & 21.3 (1.0) \\
        G014.33$-$00.64 & UC \hii\     & 21.6 & 20.4 (0.8) & 25.5 (1.4) \\
        G014.49$-$00.14 & Quiescent    & 16.6 & 14.2 (0.5) & 15.9 (0.6) \\
        G014.63$-$00.58 & UC \hii\     & 19.1 & 18.9 (0.6) & 22.9 (1.0) \\
        G015.72$-$00.59 & Protostellar & 12.1 & 14.2 (1.5) & 15.9 (2.1) \\
        G018.61$-$00.07 & Protostellar & 13.0 & 16.2 (0.7) & 18.7 (1.1) \\
        G018.89$-$00.47 & Protostellar & 22.7 & 21.8 (1.4) & 28.0 (2.5) \\
        G019.89$-$00.53 & YSO          & 20.3 & 20.6 (1.0) & 25.8 (1.8) \\
        G035.13$-$00.74 & YSO          & 19.4 & 20.1 (0.6) & 24.8 (1.0) \\
        G316.76$-$00.01 & Protostellar & 18.9 & 18.7 (0.9) & 22.6 (1.4) \\
        G351.57+00.76   & Quiescent    & 20.1 & --           & --           \\
        G353.41$-$00.36 & UC \hii\     & --   & 14.7 (1.3) & 16.5 (1.8) \\
        G354.94$-$00.54 & Quiescent    & 15.0 & --           & --           \\
        \bottomrule
    \end{tabular}
\tablefoot{Dust temperatures are from \cite{urquhart2018}. Gas rotational temperatures calculated from $\mathrm{NH_3}$ are from \cite{Deuteration_Weinen_2021}, and the kinetic temperatures are derived following the method outlined in  \citet{Tafalla_2004_tkin}. }    
\end{table}

In this section, we test whether the derived total column densities correlate with clump properties ($L\mathrm{_{bol}}$, $T_\mathrm{dust}$, $T_\mathrm{kin}$) and evolutionary stage indicator ($L_\mathrm{\odot}$/$M_\mathrm{\odot}$). The $T_\mathrm{kin}$ was derived from the $\mathrm{NH_3}$ $T_\mathrm{rot}$, following the $T_\mathrm{kin}$$-$$T_\mathrm{rot}$ relation in \citealt{Tafalla_2004_tkin} (see Table \ref{tab:temperatures}).
\begin{figure*}[ht!]
\centering
 \includegraphics[width=0.75\linewidth]{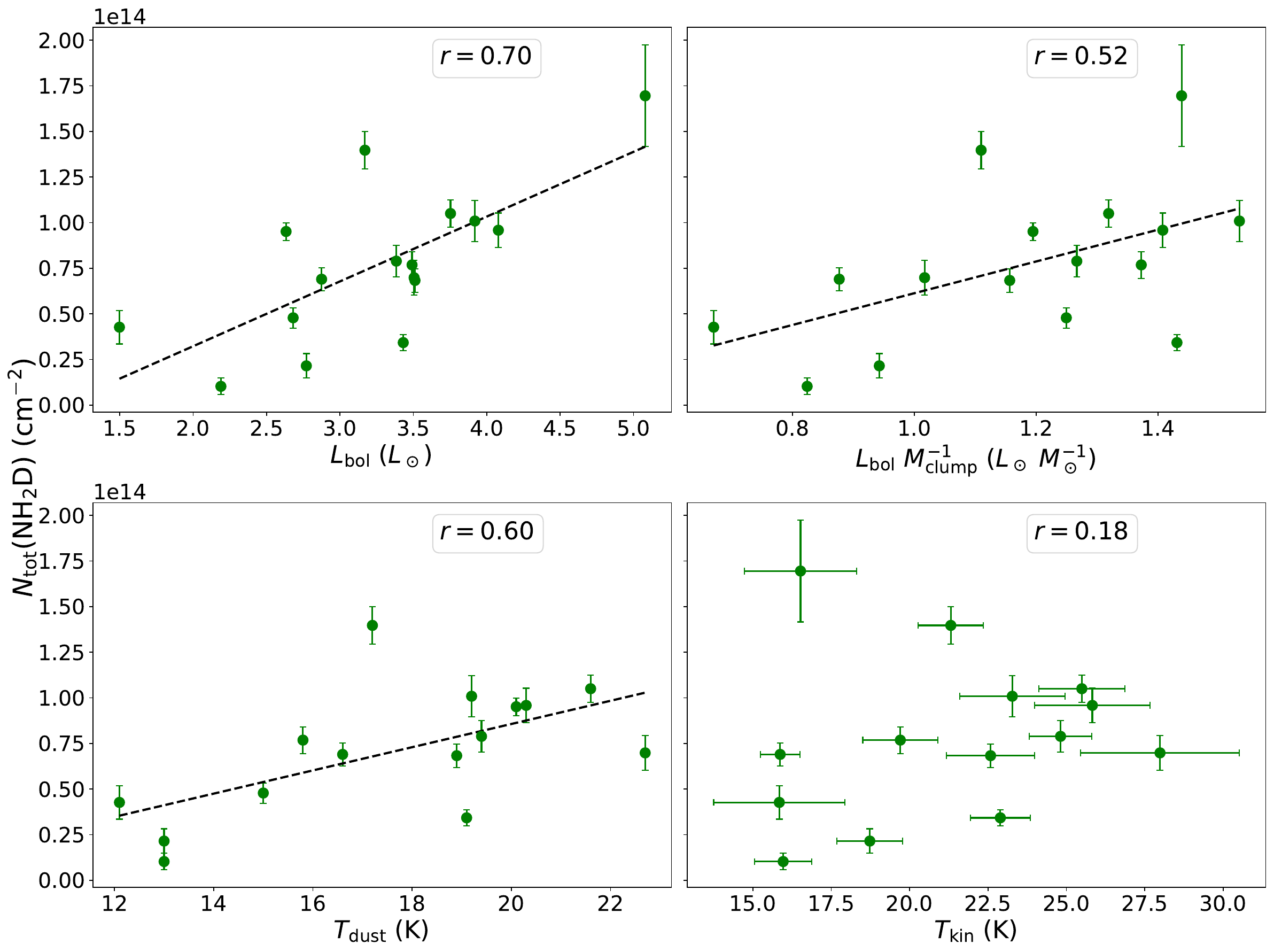}
\caption{Total column density, $N_\mathrm{tot}$, of $\mathrm{o-NH_2D}$ against bolometric luminosity, luminosity-to-mass ratio, $T_\mathrm{dust}$, and $T_\mathrm{kin}$. The black dashed line represents a linear regression fit to the data. The $r$ value denotes the Pearson's coefficient.}
\label{fig: N_tot_vs_clump_prop}
\end{figure*}

Figure \ref{fig: N_tot_vs_clump_prop} shows $N\mathrm{_{tot}}$ as a function of bolometric luminosity, $L_\mathrm{{bol}}$, luminosity-to-mass ratio, $L_\mathrm{{bol}}/M$, ${T_\mathrm{dust}}$ (available for 15 sources, see Tab.~\ref{tab:physical_parameters}), and $T_\mathrm{{kin}}$ (available for 14 sources, Tab.~ \ref{tab:temperatures}). The correlations are quantitatively examined using Pearson's coefficient, $r$, which measures the strength and direction of a linear relationship between two variables. For $r$ of 1, the correlation is strong, for $r$ close to 0 it is non-existing, and for $r $ of -1 there is a strong anti-correlation. Following the significance criterion of \citet{Marseille_et_al_2010}, the $n\sigma$
correlation threshold for a sample of $N$ sources is given by
\begin{equation}
    r_{n\sigma} = \frac{n}{\sqrt{N-1}}.
\end{equation}
For our sample sizes ($N = 14$--16, depending on data availability for each
parameter), this corresponds to $2\sigma$ (weak) thresholds of
$|r| \approx 0.52$--0.56 and $3\sigma$ (strong) thresholds of
$|r| \approx 0.78$--0.83.

No clear trend is seen in the variation of ortho-$\mathrm{NH_2D}$ $N_\mathrm{tot}$ with $T_\mathrm{kin}$ (derived from $\mathrm{NH_3}$ $T_\mathrm{rot}$) ($r = 0.18$, $N=14$; $2\sigma$ threshold
$= 0.555$). A weak ($2\sigma$) positive correlation
is found with bolometric luminosity ($r = 0.70$, $N=16$; $2\sigma$ threshold
$= 0.516$), luminosity-to-mass ratio ($r = 0.52$, $N=16$), and $T_\mathrm{dust}$ ($r = 0.60$, $N=15$).

In summary, high-mass clumps with detections of multiply deuterated species span a range of evolutionary stages, and their total column density shows a weak positive correlation with clump properties and evolutionary stages.

\subsection{Ortho-to-para ratio}
Since the interconversion between the ortho- and para- species is generally very slow via radiative and collisional processes, the two species behave as individual molecules in interstellar conditions \citep{Yamamoto}. The OPR of $\mathrm{NH_2D}$ and $\mathrm{NHD_2}$ is typically calculated from the ratio of the total column densities of the two molecules. 
Alternatively, the OPR can be estimated from upper-level column densities derived from observed transitions. This approach reduces the dependence on a full LTE analysis, but still relies on assumptions about excitation (e.g., optically thin emission and similar excitation temperatures), and is not strictly temperature independent \citep{Crockett_opr}.
This method can be used when the species have approximately equal upper energies, and reflect the global OPR. This condition is satisfied for both $\mathrm{NH_2D}$ and $\mathrm{NHD_2}$, and is therefore adopted in this work. 

Table \ref{tab:opratio_reformatted} shows the mean and median ortho-to-para ratio estimates of $\mathrm{NH_2D}$ and $\mathrm{NHD_2}$ for 17 and 3 sources, respectively. The mean and median values of the ortho-to-para ratio of $\mathrm{NH_2D}$ and $\mathrm{NHD_2}$ are consistent within the uncertainties with their expected statistical values of 3 and 2, respectively.

To assess whether the observed $\mathrm{NH_2D}$ OPR significantly deviates from the value of 3, expected from the nuclear statistical weights of 3 and 1 for $\mathrm{o-NH_2D}$ and $\mathrm{p-NH_2D}$, respectively, we applied two statistical tests. The parametric one-sample t-test evaluates whether the sample mean differs from a given value, while the non-parametric Wilcoxon signed-rank test assesses whether a single sample’s median differs from a hypothesized value. Both tests returned p-values above 0.05 (t-test: p = 0.29; Wilcoxon: p = 0.17), indicating no statistically significant deviation. Similar analyses could not be performed for $\mathrm{NHD_2}$ due to the limited number of detections of both species.

\begin{table}[ht!]
    \centering
    \caption{Ortho-to-para ratio of $\mathrm{NH_2D}$ and $\mathrm{NHD_2}$ using the upper level and total column densities}
    \label{tab:opratio_reformatted}
    \small
    \begin{tabular}{lcccc}
        \toprule
        \multirow{2}{*}{Species} & \multicolumn{2}{c}{OPR using $N_u$ } & \multicolumn{2}{c}{OPR using $N_{\text{tot}}$ } \\
        \cmidrule(lr){2-3} \cmidrule(lr){4-5}
        & Mean & Median & Mean & Median \\
        \midrule
        NH$_2$D & $2.7\pm0.2$ & $2.5\pm0.4$ & $2.9\pm0.3$ & $2.6\pm0.4$ \\
        NHD$_2$ & $1.6\pm0.7$ & $1.5\pm0.7$ & $1.6\pm0.7$ & $1.5\pm0.7$ \\
        \bottomrule
    \end{tabular}
\end{table}

\subsection{Deuterium fractionation in $\mathrm{NH_3}$} \label{deuterium fractionation}

Theory predicts and observations have confirmed that $D_\mathrm{frac}$ can be used as an evolutionary tracer in low-mass star-forming regions (\citealt{Fontani_et_al_2011} and references therein). In this section, we investigate whether the relation between deuteration and evolution holds also in the high-mass regime.

We calculated $D_\mathrm{frac}$ of $\mathrm{NH_3}$ and its isotopologues by taking a ratio of  the total column density of $\mathrm{NH_3}$ to the total column density of $\mathrm{NH_2D}$, both calculated with the $\mathrm{NH_3}$ $T_\mathrm{rot}$ (see Tab. \ref{tab:physical_parameters}):
\begin{equation}
    D_\mathrm{{frac}}= \frac{N_\mathrm{tot}\mathrm{(o-NH_2D)} + N_\mathrm{tot}\mathrm{(p-NH_2D)}}{N_\mathrm{tot}\mathrm{(NH_3)}}
    \label{NH2D/NH3}
\end{equation}

The $\mathrm{NH_3}$ column density is taken from \citealt{Deuteration_Weinen_2021}. The $\mathrm{NH_3}$ (1,1)-(3,3) inversion transitions were observed with the Effelsberg 100 m telescope, with a beamwidth (FWHM) of $40\arcsec$ at $\sim$24 GHz. The $\mathrm{NH_2D}$, $\mathrm{NHD_2}$, and $\mathrm{ND_3}$ transitions used in this work were observed with APEX/nFLASH345, with beam sizes (FWHM) of $19\arcsec$, $19\arcsec$, and $20\arcsec$ at 333, 335, and 309 GHz, respectively. To account for this difference in angular resolution, the source-averaged $\mathrm{NH_3}$ column densities of \citealt{Deuteration_Weinen_2021} were converted to beam-averaged values using the per-source beam filling factors derived in \citealt{Weinen_et_al_2012} for a $40\arcsec$ beam, following $N_\mathrm{beam-averaged} = N_\mathrm{source-averaged} \times f_\mathrm{beam}$, with $f_\mathrm{beam}$ ranging between 0.11 and 0.34 across our sample.

For $\mathrm{NH_2D}$, $\mathrm{NHD_2}$, and $\mathrm{ND_3}$, no independent source size measurements are available, so we adopted a beam filling factor of unity for these species. This assumption is supported for $\mathrm{NH_2D}$ by an intensity map (Fig.~\ref{fig: NH2D_intensity_map}, Appendix~\ref{Appendix B_NH2D_INTENSITY_MAP}) showing extended emission that fills the $19\arcsec$ beam; however, it is considered less secure for $\mathrm{NHD_2}$ and $\mathrm{ND_3}$, where no intensity maps are available. While extended emission at $19-20\arcsec$ resolution is consistent with $f=1$, it does not rule out compact substructure that would only be resolved at higher angular resolution. In the absence of source size constraints for these transitions, $D_\mathrm{frac}$ ratios involving $\mathrm{NHD_2}$ and $\mathrm{ND_3}$ should therefore be interpreted with some caution due to the uncertainty in the beam filling factor, which may be below unity.

Table \ref{tab:deuterium_fractionation_full} reports the $\mathrm{NH_3}$ deuterium fractionation for individual sources with detections. The $\mathrm{NH_3}$ deuteration ($\mathrm{NH_2D}$/$\mathrm{NH_3}$) ranges between 0.032 and 0.680, with a mean of 0.224 $\pm$ 0.047 (standard error of the mean), a median of $\mathrm{0.188^{+0.073}_{-0.059}}$ (bootstrap method), and a $\sigma$ (standard deviation) of 0.184. A relatively low $\mathrm{NH_2D/NH_3}$ is found for the quiescent phase (mean = 0.049 $\pm$ 0.010), followed by a gradual increase in the protostellar and YSO clumps (mean of 0.242 $\pm$ 0.020), and then a decrease in the UC \hii\ regions (mean of 0.143 $\pm$ 0.012). Thus, there is almost an order of magnitude change in the mean $\mathrm{NH_2D/NH_3}$ from the quiescent to the protostellar and YSO phases. Similar order of the difference in the ratios was also reported by \citet{Fontani_et_al_2011} (see Table \ref{tab:comparison}); however the drop of   $\mathrm{N_2D^{+}/N_2H^{+}}$ was in the opposite direction. 
This difference can be explained by the formation mechanisms of the two molecular species. $\mathrm{N_2H^{+}}$ and its deuterated isotopologues can only form via gas-phase reactions, and hence are easily destroyed when neutral species, e.g., CO, are released back into the gas-phase. On the other hand, $\mathrm{NH_3}$ and its deuterated isotopologues have also a grain-surface formation pathway in the earliest phases of star formation, and could therefore desorb into the gas phase due to thermal and non-thermal desorption mechanisms.

\begin{table*}[ht!]
    \centering
    \caption{Deuterium fractionation in ammonia and its isotopologues}
    \label{tab:deuterium_fractionation_full}
    \begin{tabular}{llccc}
        \toprule
        {Source} & {Stage} & {$\mathrm{NH_2D}$ / $\mathrm{NH_3}$} & {$\mathrm{NHD_2}$ / $\mathrm{NH_2D}$} & {$\mathrm{ND_3}$ / $\mathrm{NHD_2}$} \\
        \midrule
        G012.50$-$00.22   & Quiescent    & 0.032 $\pm$ 0.011 & -- & -- \\
         G014.49$-$00.14     & Quiescent    & 0.066 $\pm$ 0.006 & -- & -- \\
         G351.57+00.76     & Quiescent    & -- & 0.172 $\pm$ 0.026 & -- \\
         G354.94$-$00.54      & Quiescent    & -- & -- & -- \\
         G015.72$-$00.59  & Protostellar & 0.290 $\pm$ 0.091 & 0.171 $\pm$ 0.061 & -- \\
         G018.61$-$00.07  & Protostellar & 0.063 $\pm$ 0.016 & -- & -- \\
         G018.89$-$00.47   & Protostellar & 0.084 $\pm$ 0.012 & -- & -- \\
         G316.76$-$00.01  & Protostellar & 0.280 $\pm$ 0.027 & -- & -- \\
        G014.11$-$00.57 & YSO          & 0.162 $\pm$ 0.023 & -- & -- \\
         G014.23$-$00.51           & YSO          & 0.430 $\pm$ 0.050 & -- & -- \\
         G019.88$-$00.53           & YSO          & 0.410 $\pm$ 0.060 & -- & -- \\
        G035.13$-$00.74            & YSO          & 0.215 $\pm$ 0.021 & -- & -- \\
         G013.18+00.06  & UC \hii\     & 0.116 $\pm$ 0.012 & -- & -- \\
         G014.33$-$00.64             & UC \hii\     & 0.235 $\pm$ 0.018 & -- & -- \\
         G014.63$-$00.58             & UC \hii\     & 0.077 $\pm$ 0.010 & -- & -- \\
         G353.41$-$00.36            & UC \hii\     & 0.681 $\pm$ 0.091 & -- & -- \\
       G014.34$-$00.64 & --           & -- & 0.101 $\pm$ 0.016  & 0.011 $\pm$ 0.005 \\
        \bottomrule
    \end{tabular}
\end{table*}

\begin{figure}[ht!]
\centering
\includegraphics[width= 8 cm]{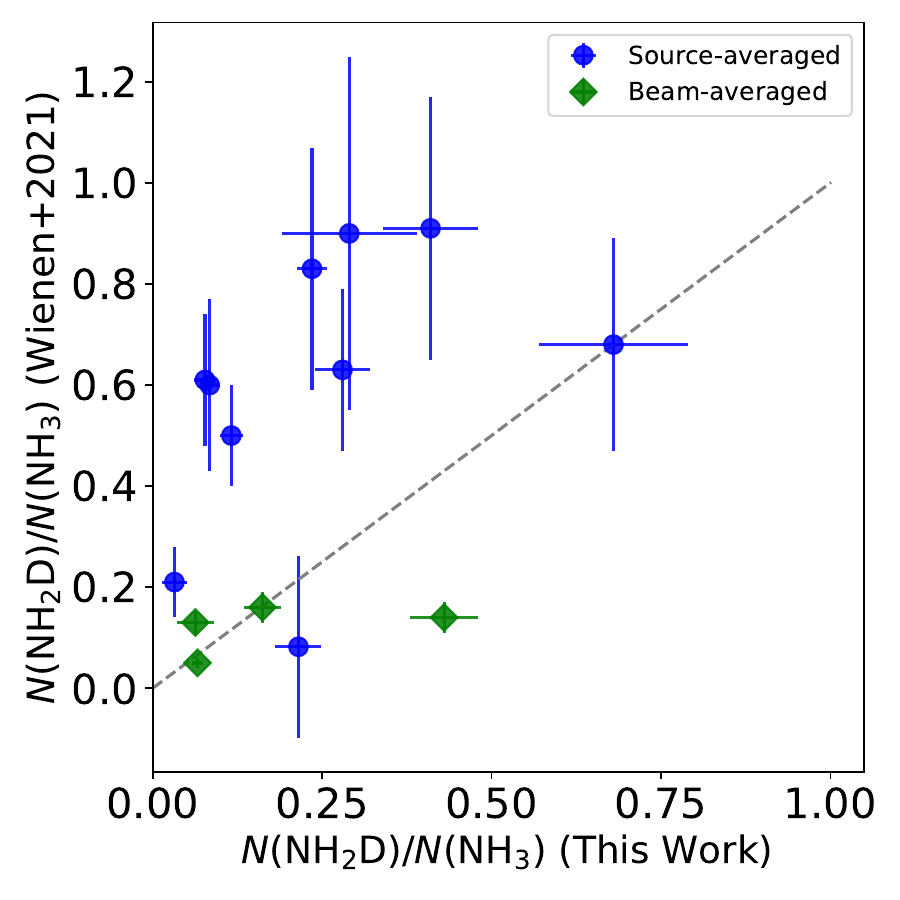}
\caption{The figure compares $\mathrm{NH_2D/NH_3}$ for sources in common between this work and that of  \citet{Deuteration_Weinen_2021}. Our values are beam-averaged estimates. Blue symbols mark sources with resolved hyperfine structure (source-averaged) in \citet{Deuteration_Weinen_2021}, while green symbols mark sources with unresolved hyperfine structure (beam-averaged). The gray dashed line is the 1:1 relation.}
\label{fig: NH_3_d_frac_comparision_with_Marion}
\end{figure}

Similarly, the deuterium fractionation in multiply deuterated species was derived from the column density ratios $\mathrm{NHD_2/NH_2D}$ and $\mathrm{ND_3/NHD_2}$ (Table \ref{tab:deuterium_fractionation_full}). We obtain a mean value of $0.148 \pm 0.024$ (standard error of the mean), and a $\sigma$ (standard deviation) of 0.042 for $\mathrm{NHD_2/NH_2D}$. These measurements provide the first report of doubly and triply deuterated ammonia in the high-mass star-forming regime. In \citet{Pillai_et_al_2007}, $\mathrm{NHD_2}$ $1_{10} - 1_{01}$ transition was targeted toward two massive star-forming regions harboring UC \hii\ regions using the IRAM 30~m telescope but was not detected, perhaps due to the more evolved stage of the sources (and thus higher clump temperature). So far, transitions of $\mathrm{ND_3}$ have only been detected toward low-mass protostars (\citealt{Roueff_et_al_2005}). 

In the steady-state gas-phase model of \citealt{Rodgers_and_Charnley_2001}, all three deuteration ratios depend on the deuteron-to-proton transfer ratio, $\bar{{R}}$,  and on the ammonia branching ratio, $\epsilon$. For $\epsilon$ of 0.69, as used by \citealt{Rodgers_and_Charnley_2001}, and $\bar{{R}}$ $\leq$ 1, the ratios scale as R($\mathrm{NH_2D}$) : R($\mathrm{NHD_2}$) : R($\mathrm{ND_3}$) = 1 : 0.49 : 0.19. We solved their equations 10-12 numerically with $\epsilon$ = 0.69, to estimate $\bar{{R}}$ from one of the observed ratio and used it to predict the other one. This comparison is limited to only two sources where two ratios are available: G015.72$-$00.59 and  
G014.34$-$00.64. For G015.72$-$00.59, we inferred the $\bar{{R}}$ $\sim$0.4 from the $\mathrm{NH_2D}$/$\mathrm{NH_3}$ ratio of 0.29 $\pm$ 0.09, providing a prediction of $\mathrm{NHD_2}$/$\mathrm{NH_2D}$ of $\approx$ 0.16; this value is consistent with the observed ratio of 0.17 $\pm$ 0.06. For G014.34$-$00.64, we inferred the $\bar{{R}}$ of $\sim$0.2 from the $\mathrm{NHD_2}$/$\mathrm{NH_2D}$ ratio of 0.10 $\pm$ 0.02. The predicted $\mathrm{ND_3}$/$\mathrm{NHD_2}$ of $\approx$ 0.04 is higher than the observed ratio of 0.011 $\pm$ 0.005, which might be due to the low S/N of the $\mathrm{ND_3}$ or the differences in excitation of the lines.

\begin{figure*}[htbp]
\centering
\includegraphics[width=0.75\linewidth]{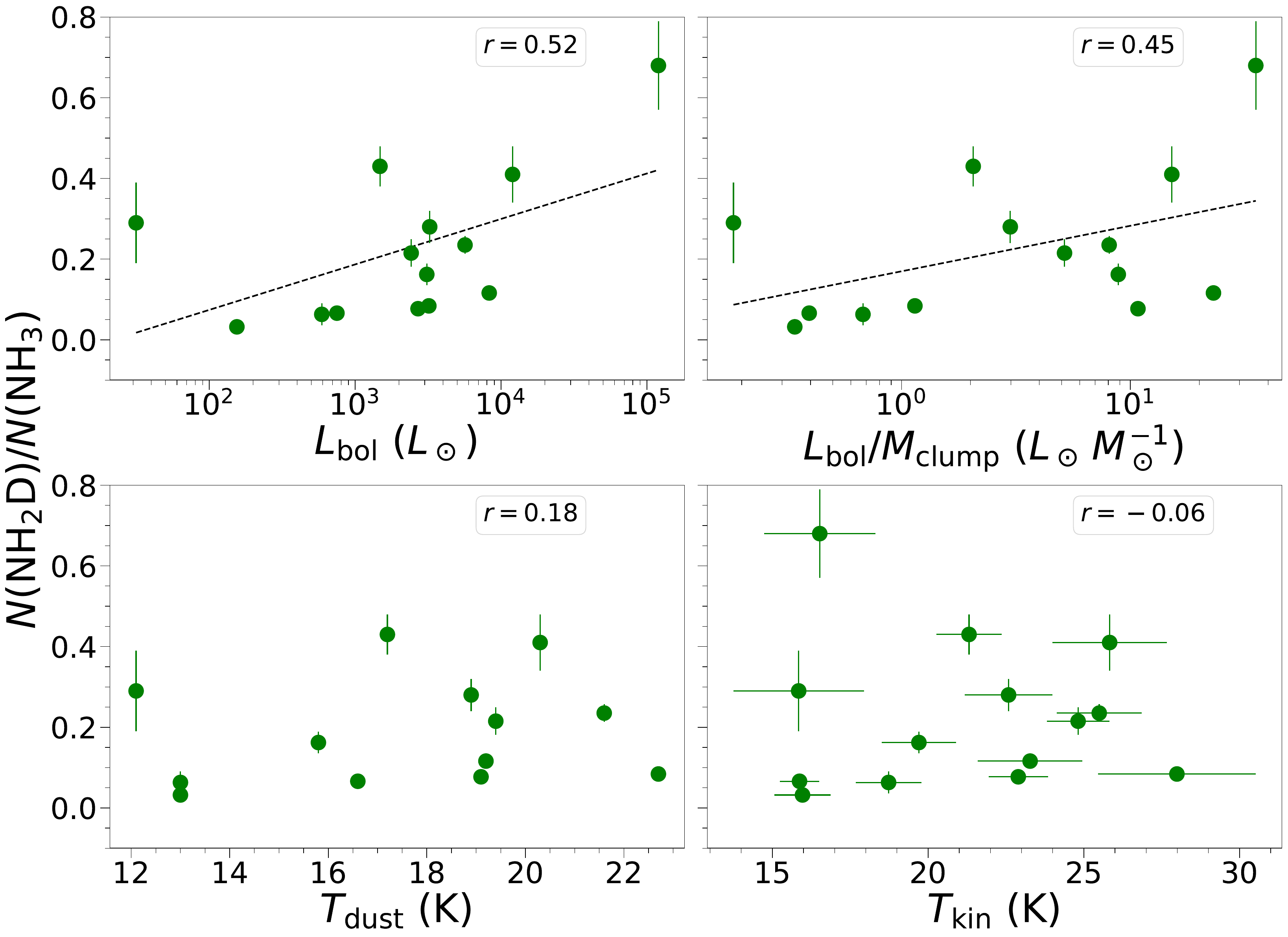}
\caption{Variation of $\mathrm{NH_2D}$/$\mathrm{NH_3}$ with clump properties and $T_\mathrm{kin}$. The black dashed line represents a linear regression fit.}
\label{fig: d_frac_vs_clump_properties}
\end{figure*}
 
\citet{Deuteration_Weinen_2021} obtained high levels of deuteration ($\mathrm{NH_2D}$/$\mathrm{NH_3}$ $\leq$ 1.6) studying the same targets in the excited transition of $\mathrm{NH_2D}$ at $\sim$86 GHz with the Mopra 22~m and IRAM 30~m facilities. They reported that $\mathrm{NH_2D}$/$\mathrm{NH_3}$ peaks during the mid-IR weak/bright evolutionary stage, corresponding to protostellar and YSO clumps in ATLASGAL. Their column densities were derived in two ways, depending on whether the hyperfine structure was resolved. For sources with resolved hyperfine components, thus well-constrained optical depths, the column densities were given as source averaged values, using source sizes derived by\citet{Weinen_et_al_2012}. For sources with unresolved hyperfine structure and unconstrained optical depth, the column densities were given as beam-averaged values. They found higher $\mathrm{NH_2D/NH_3}$ in sources with resolved hyperfine structure, than in those with unresolved hyperfine structure. This may partly reflect underestimated $\mathrm{NH_2D}$ column densities when the hyperfine structure is unresolved, since there is then no optical depth information.

In the $\sim$333 GHz observations presented here, the hyperfine structure is unresolved for all sources. We therefore derived beam-averaged column densities from the integrated line intensities, assuming optically thin emission ($\tau = 0.1$), applied no source-size correction. Figure~\ref{fig: NH_3_d_frac_comparision_with_Marion} compares our $\mathrm{NH_2D/NH_3}$ ratios with those of \citet{Deuteration_Weinen_2021} for the same sources. Our values agree reasonably well for sources where both studies rely on beam-averaged estimates. 
For sources with resolved hyperfine structure, for which \citet{Deuteration_Weinen_2021} report source-averaged estimates, our ratios are systematically lower. This is expected, when the $\mathrm{NH_2D}$ column densities are underestimated due to the lack of optical depth constraint, or due to beam dilution effects, given the different telescopes and transitions used in the two studies. 

\subsection{$D_\mathrm{frac}$ vs clump properties}
Theoretically, deuterium fractionation is expected to decrease with core evolution, and thus increasing kinetic temperature ($T_\mathrm{kin}$) (\citet{Caselli_2002_dfrac_low}). As $T_\mathrm{kin}$ rises, the backward reaction in the $\mathrm{H_3^+}$ $\xrightarrow{}$ $\mathrm{H_2D^+}$ fractionation pathway (Eqn.~\ref{eq.1.3}) becomes increasingly efficient, converting $\mathrm{H_2D^+}$ back into $\mathrm{H_3^+}$; this effect is further enhanced by a higher ortho-to-para ratio (OPR) of $\mathrm{H_2}$. In addition, neutral species such as CO can efficiently remove $\mathrm{H_2D^+}$ from the gas phase through proton transfer reactions. Both processes reduce the [$\mathrm{H_2D^+}$]/[$\mathrm{H_3^+}$] ratio and suppress deuterium fractionation (\citealt{Flower_et_al_2005}). Since the OPR of $\mathrm{H_2}$ generally increases with temperature, this effect also becomes more significant in warmer gas. 

Figure \ref{fig: d_frac_vs_clump_properties} shows observed ammonia $D_\mathrm{{frac}}$ as a function of clump properties and $T_\mathrm{kin}$. The deuteration in our sample does not show a strong anti-correlation with $T_\mathrm{kin}$ (r = -0.06) or $T_\mathrm{dust}$ (r = 0.18), and has a rather flat distribution (Figure \ref{fig: d_frac_vs_clump_properties}). This is in agreement with previous results from \citet{Deuteration_Weinen_2021} in 264 high-mass star-forming clumps at different evolutionary phases (mean $\mathrm{NH_3}$ $T_\mathrm{rot}$ = 20\,K), by \citet{Pillai_et_al_2011} in 32 IRDCs and pre/protocluster cores ($\mathrm{NH_3}$ $T_\mathrm{rot}$ in range 10-20\,K), and by \citet{Fontani_et_al_2015} ($\mathrm{NH_3}$ $T_\mathrm{rot}$ in the range 15-25\,K) in 27 dense cores associated with different stages of high-mass star formation.

Deuterium fractionation is favored during the early pre-stellar phase, when high densities and low temperatures suppress the endothermic backward reaction that destroys $\mathrm{H_2D^{+}}$, the primary driver of deuterium chemistry. As a clump evolves and a central heating source forms, the temperature rises in the inner regions. However, the cold outer envelope, traced by single dish observations, persists as a chemically active zone where deuterated molecules could continue to form efficiently. Simultaneously, deuterated species locked on the grain surfaces may be returned to the gas-phase by non-thermal desorption, thus replenishing the gas-phase reservoir. The interplay between these competing effects may account for the absence of a clear trend between deuterium fractionation and $T_\mathrm{rot}$ observed in our sample.

Contrary to the lack of anti-correlation with temperature, the
$\mathrm{NH_3}$ $D_\mathrm{frac}$ shows a positive trend with bolometric
luminosity ($r = 0.52$, $N=14$) and with luminosity-to-mass ratio
($r = 0.32$, $N=14$); however, neither reaches the $2\sigma$ significance threshold of $0.555$, and so these correlations are not considered
statistically robust given the current sample size.

\begin{figure}[htp]
\centering
\includegraphics[width=9 cm]{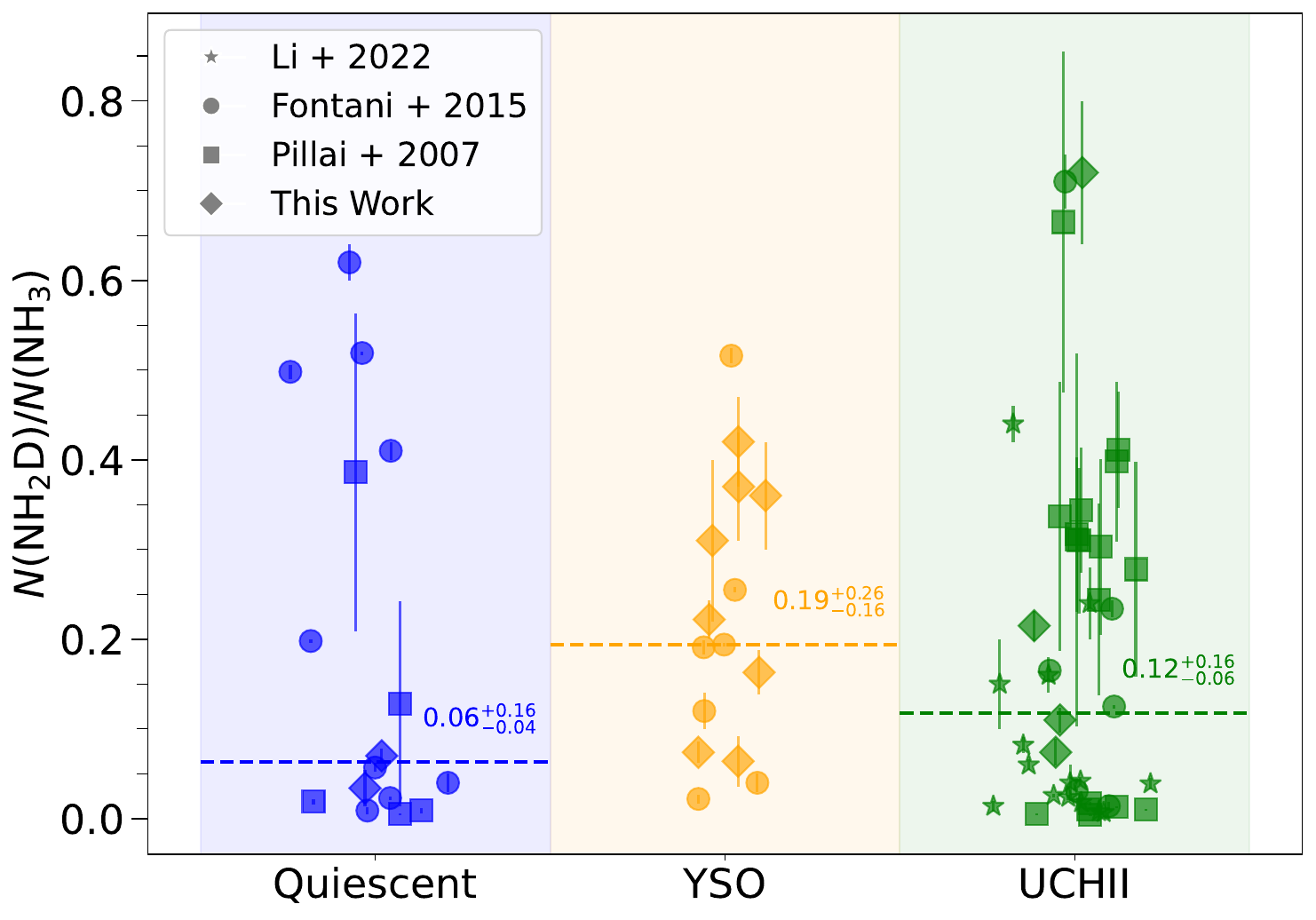}
\caption{Comparison of $\mathrm{NH_3}$ deuterium fractionation of our sample to  high-mass clumps from literature (\citealt{Pillai_et_al_2007}, \citealt{Fontani_et_al_2015}, and \citealt{Yuqiang_et_al_2022}). The YSO stage here includes protostellar clumps from this work. The horizontal dashed lines show the median values for each evolutionary stage.
}
\label{fig: NH_3_d_frac_comparision}
\end{figure}

The abundance of deuterium bound in this molecular species, as reported in this section, is orders of magnitude higher than the primordial cosmic $\mathrm{[D/H]}$ $\sim$ $10^{-5}$ (\citealt{cosmic_d/h}). This enhancement in deuterium fractionation is to be expected in cold and dense regions of the ISM, and will be discussed more in detail in the next section.
\section{Discussion} \label{discussion}

\subsection{Formation pathways of deuterated $\mathrm{NH_3}$}

Gas phase route: In cold ($\sim$10 K) dense gas, the deuterium enrichment of molecular species is initiated by the exothermic exchange reaction in equation \ref{eq.1.3}. The reverse of this reaction is negligible at low temperature because of the zero-point energy difference associated with the hydrogenated or deuterated isotopologues (\citealt{Watson_1974}, \citealt{Millar_bennet_herbst_1989}). The resulting $\mathrm{H_2D^+}$ abundance is set by the balance between this formation and its destruction by neutral species such as CO, N$_2$ and O, and by dissociative recombination with electrons. Therefore, depletion of heavy species increases the deuterium enhancement (\citealt{Rodgers_and_Charnley_2001}, \citealt{Brown_Millar_1989_gas_grain}). 

Ammonia is formed in the gas through the sequence N$_2$ $\xrightarrow{\mathrm{He^+}}$ N$^+$ $\xrightarrow{\mathrm{H_2}}$ NH$_4^+$ $\xrightarrow{e^-}$ NH$_3$ (\citealt{Rodgers_and_Charnley_2001}). It is deuterated by transfer of a deuteron from the available deuterated ions XD$^+$ (primarily $\mathrm{H_2D^+}$, $\mathrm{DCO^+}$ and $\mathrm{N_2D^+}$), this process competes with proton transfer from the corresponding XH$^+$ ions. Deuteron transfer to NH$_3$ gives $\mathrm{NH_3D^+}$, and its dissociative recombination yields $\mathrm{NH_2D}$. Repeated deuteron transfer to NH$_2$D and NHD$_2$ produces $\mathrm{NHD_2}$ and $\mathrm{ND_3}$ in the same way, through $\mathrm{NH_2D_2^+}$ and $\mathrm{NHD_3^+}$. A minor additional route to singly deuterated ammonia is the reaction N$^+$ + HD, which occurs preferentially when the H$_2$ OPR is low (\citealt{Tine_2000}), but it cannot produce NHD$_2$. 

The scheme above treats the initiation of multiply deuterated species only through $\mathrm{H_2D^+}$ and its daughter ions. However, in dense and strongly depleted gas, the fractionation can proceed further, with $\mathrm{H_2D^+}$ reacting with HD (and D$_2$) to form the multiply deuterated ions $\mathrm{HD_2^+}$ and then $\mathrm{D_3^+}$ (\citealt{Roberts_Millar_Herbst_2003} and references therein). Like $\mathrm{H_2D^+}$, each of these ions transfers a single deuteron per reaction with a neutral. In a 10 K accretion model with $n(\mathrm{H_2})=10^4$ cm$^{-3}$, however, including them changes the deuteration of NH$_3$ only marginally, because $\mathrm{HD_2^+}$ forms at the expense of $\mathrm{H_2D^+}$ (\citealt{Roberts_Millar_Herbst_2003}). The effect becomes large at higher densities, where ionization is lower and depletion is stronger. In a model with $n(\mathrm{H_2})=1.5\times10^6$ cm$^{-3}$, $\mathrm{D_3^+}$ becomes the most abundant form of $\mathrm{H_3^+}$. In this case, the peak ratios rise from $\mathrm{NHD_2/NH_3}\approx0.26$ and $\mathrm{ND_3/NH_3}\approx0.02$ without $\mathrm{HD_2^+}$ and $\mathrm{D_3^+}$ to about 2.7 and 0.96 with them (Table 1 in \citealt{Roberts_Millar_Herbst_2003}). Their explanation is that the usual assumption that XD$^+$/XH$^+$ is one third of $[\mathrm{H_2D^+}]/[\mathrm{H_3^+}]$ holds only when $\mathrm{H_2D^+}\ll\mathrm{H_3^+}$. When $\mathrm{H_2D^+}$ dominates, the maximum $\mathrm{DCO^+}$ or $\mathrm{N_2D^+}$ fractionation obtainable from it is 0.5. Adding $\mathrm{HD_2^+}$ and $\mathrm{D_3^+}$ lifts this limit and lets more deuterium reach the neutral species. These peak values are only applicable to heavily depleted prestellar conditions. For an N$_2$-rich, CO-depleted L1544-like model the ratios stay lower, at about $\mathrm{NH_2D/NH_3}\approx0.3$–0.8, $\mathrm{NHD_2/NH_3}\approx0.07$–0.25 and $\mathrm{ND_3/NH_3}\lesssim0.03$ (\citealt{Roberts_Millar_Herbst_2003}).

Grain-surface route: Singly and doubly deuterated ammonia can also form on grain mantles through successive additions of H and D atoms to atomic N (\citealt{Brown_millar_grain_multi}). In this scheme the fractionation is proportional to the gas-phase atomic D/H ratio, $R_s(\mathrm{NH_2D})=\tfrac{3}{\sqrt2}R(\mathrm{D})$, $R_s(\mathrm{NHD_2})=\tfrac{1}{\sqrt2}R(\mathrm{D})$ and $R_s(\mathrm{ND_3})=\tfrac{1}{3\sqrt2}R(\mathrm{D})$, where $R_s$ is the surface fractionation ratio (\citealt{Rodgers_and_Charnley_2001}). The ammonia reaches the gas only if the mantle is returned to it, through thermal or non-thermal desorption processes. The two routes are linked, as the gas-phase multiply deuterated $\mathrm{H_3^+}$ chemistry also drives the atomic D/H ratio to $\geq0.3$ for at least $10^5$ yr in dense depleted cores. As the heavy species freeze out, D and H atoms also stick, at least partially, and drive hydrogenation and deuteration on the grain surface until warming releases the mantle to the gas (\citealt{Roberts_Millar_Herbst_2003}).

\subsection{$\mathrm{NH_3}$ deuteration in high-mass star-forming clumps}

Nitrogen-bearing species such as $\mathrm{N_{2}H^{+}}$ and $\mathrm{NH_{3}}$ survive much longer in the gas phase than other molecules like CO (\citealt{Bergin_Langer_1997}). \citet{Tafalla_et_al_2002} found that the fractional abundances of these N-bearing species in pre-stellar cores either remained constant or increased with increasing density, thus making observations of species such as $\mathrm{N_2D^{+}}$ and $\mathrm{NH_3}$ an excellent probe of cold and dense clouds (\citealt{1Ho_Townes_1983}).

The formation of deuterated species is boosted by a combination of low temperatures ($\leq$ 20\,K) and high densities (\mbox{$\geq$ $\mathrm{10^{4}}$} $\mathrm{cm^{-3}}$), which facilitates depletion of CO and other neutrals, further enhancing the relative abundance between a species containing D and its hydrogenated counterpart.
In section \ref{deuterium fractionation}, we derived the $\mathrm{NH_3}$ deuterium fractionation in the range $0.03-0.72$, with an average $D_\mathrm{{frac}}$ value of $\sim$0.2. The $\mathrm{NH_2D}$/$\mathrm{NH_3}$ ratio of $\sim$0.7 in source G353.41$-$00.36 reported in this work is among the higher values given in the literature (\citealt{Deuteration_Weinen_2021}: 1.6, \citealt{Fontani_et_al_2015}: 1.4, \citealt{Pillai_et_al_2007}: 0.7), and is the most luminous source in the sample.

Observations of $\mathrm{NH_2D}$ across various evolutionary stages of high-mass star formation have shown that deuterium fractionation in ammonia tends to remain significant throughout the process. Enhanced $\mathrm{NH_3}$ deuteration has been reported during the protostellar phase, with significant levels persisting even in more evolved \hii\ regions (\citealt{Fontani_et_al_2015}). Similar trends have been identified in massive pre/protocluster cores as well as in infrared dark clouds, where a broad range of $D_\mathrm{{frac}}$ values has been measured (0.004$-$0.7; \citealt{Pillai_et_al_2007}). More recent studies have found even higher deuterium fractions, reaching up to unity in some cases, with peak $\mathrm{NH_2D}$/$\mathrm{NH_3}$ ratios occurring around the protostellar and YSO stages ($0.007-1.6$; \citealt{Deuteration_Weinen_2021}). 
A recent study by \citet{Yuqiang_et_al_2022} on deuterated ammonia in Galactic massive star-forming regions (late evolutionary stage) reported $\mathrm{NH_3}$ deuteration ratios in the range of 0.008 to 0.44, and one of their sources, G014.33$-$00.64, overlaps with our target sample. The $\mathrm{NH_2D}$/$\mathrm{NH_3}$ ratio they report for this source is 0.24 $\pm$ 0.04, which is in good agreement with the value of $\sim$0.235 $\pm$ 0.022 derived in this work. 

Figure \ref{fig: NH_3_d_frac_comparision} compares deuteration in $\mathrm{NH_3}$ across different samples (\citealt{Pillai_et_al_2007}, \citealt{Fontani_et_al_2015}, and \citealt{Yuqiang_et_al_2022}), clustering similar evolutionary stages (16 quiescent, 15 YSO, 42 UC \hii\ regions). The median values of $\mathrm{NH_2D}$/$\mathrm{NH_3}$ show a clear and systematic variation across evolutionary stages, going from $0.06^{+0.16}_{-0.04}$ in the quiescent stage, to peaking at the YSO/protostellar stage ($0.19^{+0.26}_{-0.16}$), and then decreasing to $0.12^{+0.16}_{-0.06}$in the UC \hii\ stage. This is consistent with the trend already identified in our self-consistent sample alone (Sect.~\ref{deuterium fractionation}), where the same evolutionary increase in $\mathrm{NH_2D}$/$\mathrm{NH_3}$ from the quiescent to the YSO/protostellar stage is also seen when comparing the mean values. These results are consistent with the trend reported in \citealt{Zahorecz_h2co_2021} studying deuteration in $\mathrm{H_2CO}$, a molecule that is similar to $\mathrm{NH_3}$ in paths of formation. \citealt{Zahorecz_h2co_2021} reported that the column density ratio of HDCO/$\mathrm{H_2CO}$ peaks at $\sim$0.13 in the earlier evolutionary stages (HMSCs/HMPOs) and then declines by an order of magnitude towards the UC \hii\ phase to $\sim$0.01.

By combining the results of our study with the literature data (Fig.~\ref{fig: NH_3_d_frac_comparision}), the mean value of $\mathrm{NH_2D}$/$\mathrm{NH_3}$ remains comparable across the three evolutionary stages, however. For the quiescent stage, the mean is 0.19 $\pm$ 0.05 (Standard Mean Error, SME) with a $\sigma$ of 0.22, for YSO and Protostellar clumps the mean is 0.22 $\pm$ 0.04 (SME) with a $\sigma$ of 0.15, and for the UC \hii\ regions the mean of 0.18 $\pm$ 0.03 with a $\sigma$ of 0.20 is measured. Noteworthy, the large standard deviations relative to the mean values indicate the broad, right-skewed distributions of $\mathrm{NH_2D}$/$\mathrm{NH_3}$ within each evolutionary stage, when results from multiple studies with different telescope beams, molecular transitions, and criteria for evolutionary stage classification are combined (see Table \ref{tab:comparison}).
Thus, we interpret the flattening of the mean in the combined literature sample as a consequence of the added scatter and methodological heterogeneity from combining independent studies. 

The observed variation across the evolutionary stages in the $\mathrm{NH_2D}/\mathrm{NH_3}$ ratio likely reflects the changing chemistry of deuterated ammonia throughout clump evolution. Besides gas-phase formation, deuterated ammonia can also be synthesized on dust-grain surfaces (\citealt{Aikawa_et_al_2005}). Under the cold and dense conditions characteristic of early evolutionary stages, deuterated species freeze out onto grains forming icy mantles. As the clump evolves and its temperature slowly increases, these molecules can progressively desorb into the gas phase, producing an intermediate enhancement in $D_\mathrm{frac}$. At more advanced stages, elevated temperatures suppress deuterium fractionation and accelerate the destruction of deuterated species, causing a decline in $D_\mathrm{frac}$. The dominant desorption processes are expected to evolve from predominantly non-thermal (photo-desorption, cosmic-ray induced desorption, and chemical desorption, see \citealt{Harju_et_al_2024} and references therein) to thermal mechanisms. 

In this study, the clumps do not have elevated beam-averaged dust temperatures, which suggests that non-thermal desorption mechanisms may contribute significantly to returning deuterated species from grains to the gas phase. However, these are beam-average values, and might include sources with even higher temperatures on small scales. Around these embedded heating sources, thermal desorption of deuterated species may occur locally. In addition, the limitations of the observational instrument must also be considered. Single-dish observations do not isolate emission from the core of the high-mass clump alone, but also include contributions from the surrounding cold envelope, where deuterated species are still being formed. The apparent enhancement in deuteration observed at more advanced evolutionary stages may therefore originate, at least in part, from these outer regions. Moreover, the observations from the literature may probe different gas components than those in our own sample, given differences in telescope beams and transition, which could introduce additional scatter beyond the intrinsic astrophysical variation. 

\begin{figure}[tp]
\centering
\includegraphics[width=9 cm]{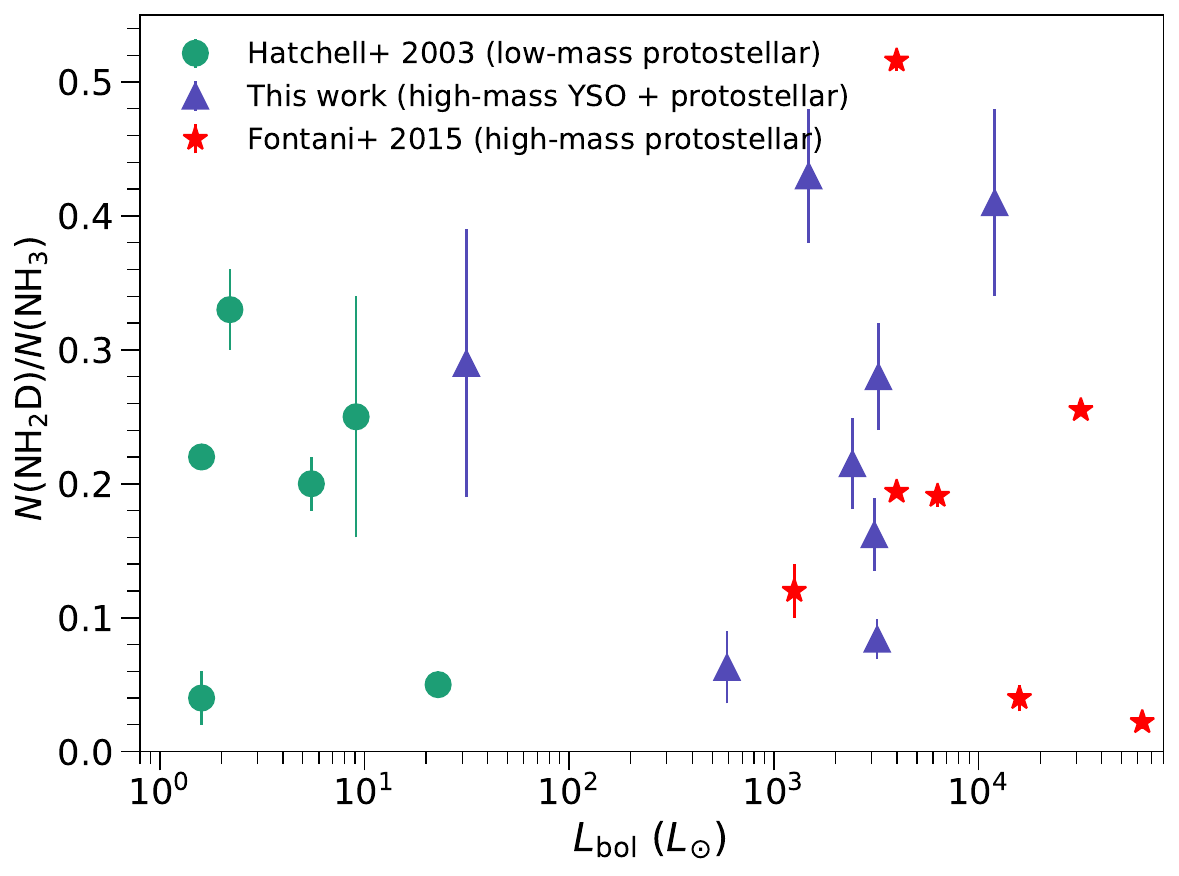}
\caption{Comparison of $\mathrm{NH_3}$ deuterium fractionation toward high-mass clumps (YSO and protostellar) to low-mass protostellar objects in literature \citep{Hatchell_2003}.}
\label{fig: NH_3_d_frac_comparision_with_low}
\end{figure}
\subsection{Comparisons with low-mass protostars}

A theoretical relation was found between deuterium fractionation ($D_\mathrm{{frac}}$) and the core evolution in the low-mass case by \citet{Caselli_2002_dfrac_low}. The relation predicted an increase in $D_\mathrm{{frac}}$ with the evolution of the star-less core toward the onset of gravitational collapse. As the core density profile gets centrally peaked, the freeze-out of CO also increases, thereby enhancing the abundance of deuterated molecules. With the birth of the young stellar object in the core, the surrounding gas is heated, evaporating the CO back into the gas phase, and destroying the deuterated species, leading to a decrease in $D_\mathrm{{frac}}$. This theoretical prediction was later confirmed with observations in the low mass regime. $D_\mathrm{{frac}}$ and the column density of $\mathrm{H_{2}D^{+}}$, the parent species of most of the deuterated molecules formed in gas phase (e.g. $\mathrm{DNC}$, $\mathrm{N_2D^+}$), increase in starless cores close to the onset of gravitational collapse, and then declines upon the formation of the central protostar and evolution of the core (\citealt{Crapsi_et_al_2005}, \citealt{Emprechtinger_2009}, \citealt{Caselli_2008}).

\citet{Hatchell_2003} studied $\mathrm{NH_3}$ deuteration in 11 low-mass protostellar objects in Perseus, Taurus, and Orion, and obtained a higher degree of deuteration compared to a previous study of the sources by \citet{Shah_and_Wooten_2001}. A comparatively smaller beam (80-90$^{\prime\prime}$; \citet{Shah_and_Wooten_2001} and 27$^{\prime\prime}$; \citet{Hatchell_2003}) observing at smaller scales (core vicinity) could explain the enhancement in fractionation, thus supporting the idea that $\mathrm{NH_2D}$/$\mathrm{NH_3}$ is reduced away from the core.
 
Figure \ref{fig: NH_3_d_frac_comparision_with_low} shows the comparison of  $\mathrm{NH_2D}$/$\mathrm{NH_3}$ ratio between low-mass protostellar objects (\citealt{Hatchell_2003}) and the high-mass protostellar objects from this work and \citealt{Fontani_et_al_2015}. The quiescent clumps and UC\hii\ regions are not included in the comparison because the target sample from \citet{Hatchell_2003} were exclusively protostellar objects in Perseus, Taurus, and Orion. 

The two populations differ in mass, luminosity, and volume density. However, their $\mathrm{NH_2D}$/$\mathrm{NH_3}$ ratio values are comparable, suggesting at least similar levels of deuteration across low- and high-mass star-forming regions. The lack of correlation with the bolometric luminosity, contrary to the trend seen in Fig.~\ref{fig: d_frac_vs_clump_properties}, likely results from different beam filling factors and source scales across the three samples. Some differences between this work and \cite{Fontani_et_al_2011} could be attributed to differences in classification methods of high-mass clumps.

\subsection{Multiply deuterated species of NH$_3$}
While $\mathrm{NH_3}$ is commonly observed in media spanning a wide range of physical and chemical environments, the detection of its multiply deuterated species ($\mathrm{NHD_2}$ and $\mathrm{ND_3}$) is restricted to cold regions (\citealt{Daneil_2016_collisonal_rates}). This behavior is attributed to a  dichotomy created in the chemical network due to the differences of zero-point energies associated with the hydrogenated and deuterated species. The reactions leading to deuterated species generally have enhanced exothermicities in comparison to the equivalent reactions that involve their hydrogenated counterparts (\citealt{Daneil_2016_collisonal_rates}). This leads to a significant deuterium enrichment at low temperatures, supported by the availability of mainly para-$\mathrm{H_2}$ (\citealt{Flower_et_al_2005}). The abundance of the $\mathrm{NH_3}$ isotopologues, on the grain surfaces,  decreases with the number of deuterium atoms, going from $\mathrm{NH_2D}$ to $\mathrm{ND_3}$ (\citealt{Daneil_2016_collisonal_rates}). Given the characteristics of initial stages of high-mass star-formation that harbor low gas temperatures (T $\leq$ 20\,K), and high densities of $n(\mathrm{H_2}) \leq 10^7~\mathrm{cm^{-3}}$, the low abundances of the multiply deuterated isotopologues imply that the signal associated with the molecular species is weak, making $\mathrm{NHD_2}$ and $\mathrm{ND_3}$ hard to detect with current facilities or requiring long integration times (\citealt{Daneil_2016_collisonal_rates}). As a result, studies of deuterated ammonia in high-mass star-forming regions have been largely limited to $\mathrm{NH_2D}$, with no confirmed detections of the doubly and triply deuterated species reported to date, to the best of our knowledge. This observational gap has hindered constraints on deuterium fractionation in the high-mass regime.

\begin{figure}[tp]
\centering
\includegraphics[width=9 cm]{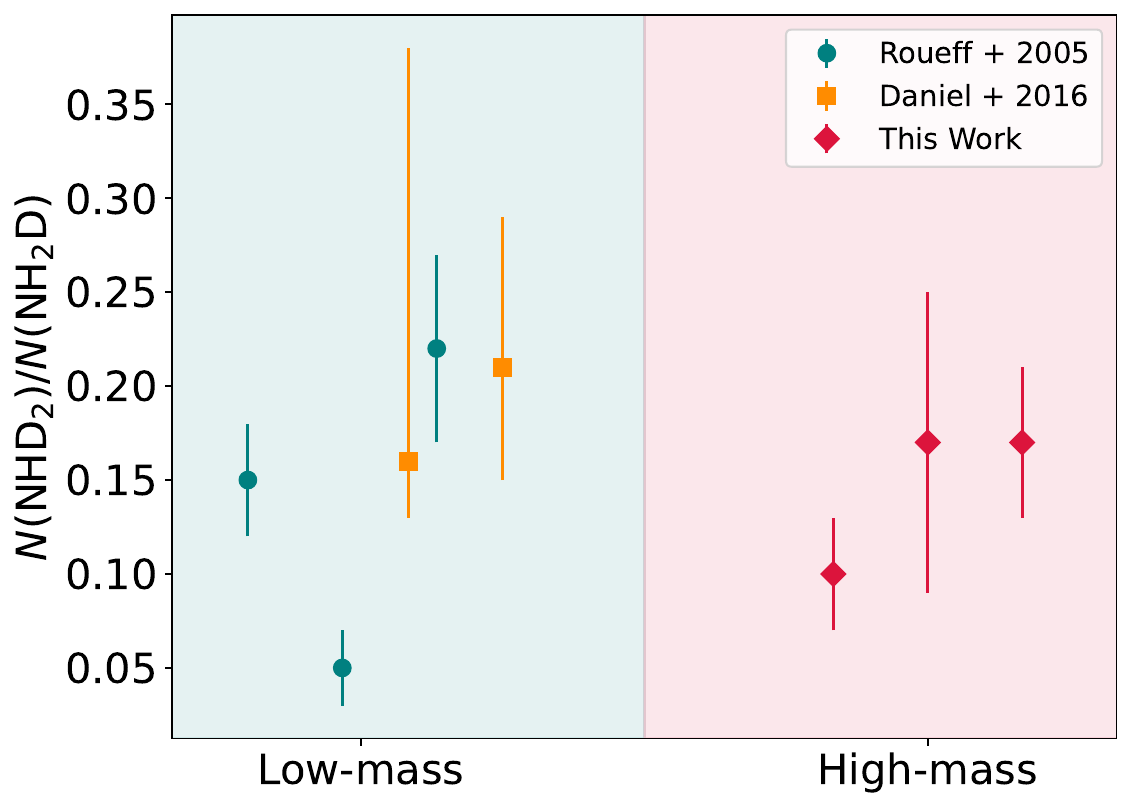}
\caption{Comparison of [$\mathrm{NHD_2}$/$\mathrm{NH_2D}$] of this sample to low-mass samples in literature (\citealt{Daneil_2016_collisonal_rates} and \citealt{Roueff_et_al_2005}).}
\label{fig: NHD_2/NH_2D comparision with other samples}
\end{figure}

Figure \ref{fig: NHD_2/NH_2D comparision with other samples} compares the [$\mathrm{NHD_2}$/$\mathrm{NH_2D}$] ratio derived in this work with values reported for low-mass star-forming regions by \citet{Daneil_2016_collisonal_rates} (Barnard 1b and IRAS 16293E) and \citet{Roueff_et_al_2005} (Barnard 1, LDN 134N, and LDN 1689N), showing good overall agreement. This suggests that comparable level of advanced deuteration is present in high-mass star-forming regions as well. Despite the physical and likely chemical differences between the two populations, similar abundances of multiply deuterated species are observed, indicating that deuterium chemistry remains active and substantial in both types of environments. A more statistically significant sample would be required to further investigate the origin and abundance of multiply deuterated species in such environments. 

Although limited, observations of ground-state rotational lines of triply deuterated ammonia ($\mathrm{ND_3}$) have been reported in multiple low-mass objects. Gas-phase chemistry as well as grain-surface chemistry models predict $\mathrm{NH_2D}$/$\mathrm{NH_3}$ > $\mathrm{NHD_2}$/$\mathrm{NH_2D}$ > $\mathrm{ND_3}$/$\mathrm{NHD_2}$, unless deuteron transfer reactions are much more rapid than proton transfers (\citealt{Rodgers_and_Charnley_2001}). \citet{Lis_et_al_2006} studied the ground state rotational lines of $\mathrm{ND_3}$ towards LDN 1689N, Barnard 1, and LDN 1544 molecular clouds (low-mass), reporting a $\mathrm{ND_3}$/$\mathrm{NHD_2}$ abundance ratio of $\sim$3 \%, 10 \%, and 7 \% in LDN 1689N, Barnard 1, and LDN 1544, respectively. All four isotopologues of $\mathrm{NH_3}$ were detected towards Barnard 1 and LDN 1689N by \citet{Roueff_et_al_2005}, reporting a $\mathrm{ND_3}$/$\mathrm{NHD_2}$ ratio of 0.033 $\pm$ 0.01 and 0.024 $\pm$ 0.01 respectively. In a more recent study by \citet{Daneil_2016_collisonal_rates}, updated collisional rate coefficients were used to determine the $\mathrm{ND_3}$/$\mathrm{NHD_2}$ ratio in the same sources, revising the values to $\mathrm{0.11^{+0.09}_{-0.04}}$ for Barnard 1 and $\mathrm{0.05^{+0.02}_{-0.01}}$ for IRAS 16293E. The $\mathrm{ND_3}$/$\mathrm{NHD_2}$ ratio determined in this work (0.011 $\pm$ 0.005) is reasonably consistent with values reported in low-mass studies. However, to investigate deuterium chemistry and how the column density ratio evolves with each substitution of H $\rightarrow$ D ($\mathrm{NH_2D}$ $\rightarrow$ $\mathrm{NHD_2}$ $\rightarrow$ $\mathrm{ND_3}$), we need additional $\mathrm{NH_3}$ observations of the special source G014.34$-$00.64, preferably interferometric, since deuterated ammonia emission might not necessarily peak with the dust continuum.

\section{Conclusions} \label{conclusion}

We observed the $\sim$333 GHz $\mathrm{NH_2D}$, $\sim$335 GHz $\mathrm{NHD_2}$, and $\sim$309 GHz $\mathrm{ND_3}$ lines toward 17 high-mass clumps (16 ATLASGAL clumps + G014.34$-$00.64) using the APEX 12~m telescope. The main results are summarised as follows.

\begin{enumerate}

\item We report the first detections of multiply deuterated ammonia isotopologues in high-mass clumps. Both ortho- and para- $\mathrm{NH_2D}$ are detected toward a total of 17 sources, ortho- $\mathrm{NHD_2}$ in 5 sources, para- $\mathrm{NHD_2}$ in 3 sources, and meta- $\mathrm{ND_3}$ in 1 source.

\item The NH$_3$ deuteration fraction, derived from the column density ratio, $\mathrm{NH_2D}$/$\mathrm{NH_3}$, spans from 0.03 to 0.68 with a mean value of 0.22 $\pm$ 0.01, consistent with previous measurements in high-mass star-forming regions and confirming that high levels of deuteration are common in these environments.

\item The deuterium fractionation derived from multiply deuterated species is $\sim$0.2 from the $\mathrm{NHD_2}$/$\mathrm{NH_2D}$ ratio and $\sim$0.01 from the $\mathrm{ND_3}$/$\mathrm{NHD_2}$ ratio, indicating that significant deuteration is maintained even at advanced substitution levels.

\item The mean OPR upper-level column density ratios of $\mathrm{NH_2D}$ (2.7 $\pm$ 0.4) and $\mathrm{NHD_2}$ (1.6 $\pm$ 0.7) agree, within uncertainties, with the expected statistical values and with measurements in both low- and high-mass star-forming regions.

\item No clear (anti-)correlation is found between the NH$_3$ deuterium fractionation and NH$_3$ rotational temperature. The flat and scattered distribution suggests that the gas temperature might not be the primary parameter controlling the observed deuteration levels.

\item In a combined sample, the median ratio of $\mathrm{NH_2D}$/$\mathrm{NH_3}$ peaks at intermediate evolutionary stage (protostellar and YSO clumps) and decreases towards more evolved UC~\hii\ regions. This behavior is consistent with the expectation that deuteration is inherited from an earlier cold phase and is progressively reduced as the sources evolve and warm up.

\end{enumerate}

The column densities and deuterium fractionation ratios derived here provide a natural starting point for non-LTE radiative transfer modelling, which would enable tighter constraints on the physical conditions driving ammonia deuteration in high-mass clumps and allow direct comparison with astrochemical model predictions for multiply deuterated species. Additionally, performing interferometric follow-up at high angular resolution would be necessary to disentangle the contribution of compact dense cores from the surrounding envelope, and to clarify the role of local physical conditions in setting the observed spread in $D_\mathrm{_{frac}}$.

\begin{acknowledgements}
S.K. would like to thank Dr. Jorma Harju Sakari for his important insights and useful discussions. This publication is based on data acquired with the Atacama Pathfinder Experiment (APEX) under project numbers M0024-97, M9517A-101. APEX is a collaboration between the Max-Planck-Institut fur Radioastronomie, the European Southern Observatory, and the Onsala Space Observatory. S.K. and A.K. acknowledge support from the Polish National Science Center SONATA BIS grant No. 2024/54/E/ST9/00314. A.\,M.\,J. thanks the support of the Max Planck Gesellschaft. In addition P\,.S., A.\,K., F.\,W. and A.\,M.\,J. acknowledge support via the Collaborative Research Centre 1601 (project ID: 500700252, sub-projects A1, A2,B1 and B2) and by the Deutsche Forschungsgemeinschaft (DFG, German Research Foundation) under Germany’s Excellence Strategy EXC 3037 – 533607693 - Our Dynamic Universe. Part of this work was supported by the German
      \emph{Deut\-sche For\-schungs\-ge\-mein\-schaft, DFG\/} project number Ts~17/2--1. 
\end{acknowledgements}

   \bibliographystyle{aa} 
  \bibliography{lit-2.bib}

\appendix 

\section{$\mathrm{NH_2D}$ in G014.34$-$00.64}\label{NH_2D_in_G14.34}

The source G014.34$-$00.64 was discovered by chance while observing an ATLASGAL source G014.33$-$00.64. The source was observed as in-the-fly mode on 2018-09-03 in project M-101.F-9517A-2018 with the APEX/nFLASH345 receiver. The beam size is the same as for the other $\mathrm{NH_2D}$ line observations. Figure \ref{NH_2D_in_G14.34} shows the 870 $\mu$m dust continuum emission of the ATLASGAL clump G014.33$-$00.64 overlaid with $\mathrm{NH_2D}$ ($\sim$333 GHz) integrated intensity contours in white, the contours are 30, 50, 70, 90 \% of the peak integrated line emission. 

\begin{figure}[htp]
\centering
\includegraphics[width=9 cm]{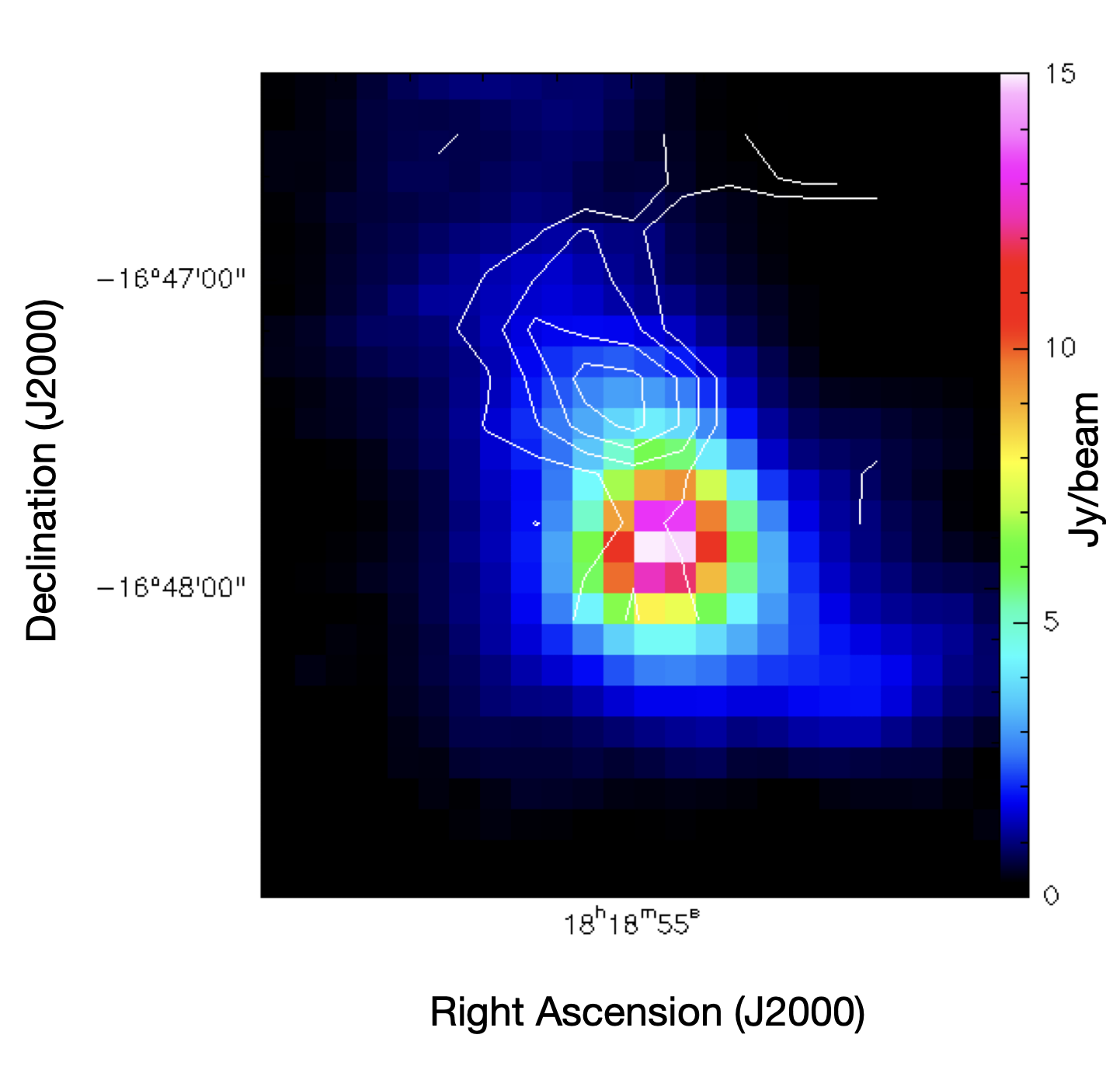}
\caption{870 $\mu$m dust continuum emission of the ATLASGAL clump G014.33$-$00.64 shown in colour, overlaid with $\mathrm{NH_2D}$ ($\sim$333 GHz) integrated intensity contours in white. The dust emission peaks at the position of the UC~\hii\ region G014.33$-$00.64 at RA: 18$^{\rm h}$18$^{\rm m}$54\fs48, DEC: $-$16\degr47\farcm50\farcs1, while the $\mathrm{NH_2D}$ emission peaks at the position of G014.34$-$00.64 at RA: 18$^{\rm h}$18$^{\rm m}$54\fs96, DEC: $-$16\degr47\farcm19\farcs6) offset by $\sim$31-arcsec to the north-east. This spatial offset could suggest the presence of a dense clump at an earlier evolutionary stage, prior to the onset of significant star-formation.}
\label{fig: NH_2D in G14.330ff}
\end{figure}

\section{Line parameters and column densities}\label{Appendix A}

The line parameters derived from the spectral analysis and the corresponding column densities of the observed deuterated ammonia isotopologues are reported in Table \ref{tab:line parameters and densities}. The table lists the results obtained for the $\mathrm{NH_2D}$, $\mathrm{NHD_2}$, and $\mathrm{ND_3}$ transitions observed at $\sim$333, $\sim$335, and $\sim$309 GHz for the complete source sample. These quantities constitute the basis for the deuterium fractionation analysis discussed in Section \ref{deuterium fractionation}.

The integrated intensity of ortho-$\mathrm{NH_2D}$ was used to derive the ortho-$\mathrm{NH_2D}$ line luminosity, $L\mathrm{(NH_2D)}$, using Equation 2 from \citet{Wu_et_al}:
\begin{equation}
     L_{\mathrm{NH_2D}} = 23.5 \times 10^{-6} \mathrm{D^{2}}\frac{ \pi \theta^{2}_{s}}{4ln2}\frac{\theta^{2}_{s}+\theta^{2}_{beam}}{\theta^{2}_{s}} \int Tdv
     \label{Upper level column density with line intensity}
\end{equation}

\begin{figure*}[ht!]
\centering
 \includegraphics[width=0.75\linewidth]{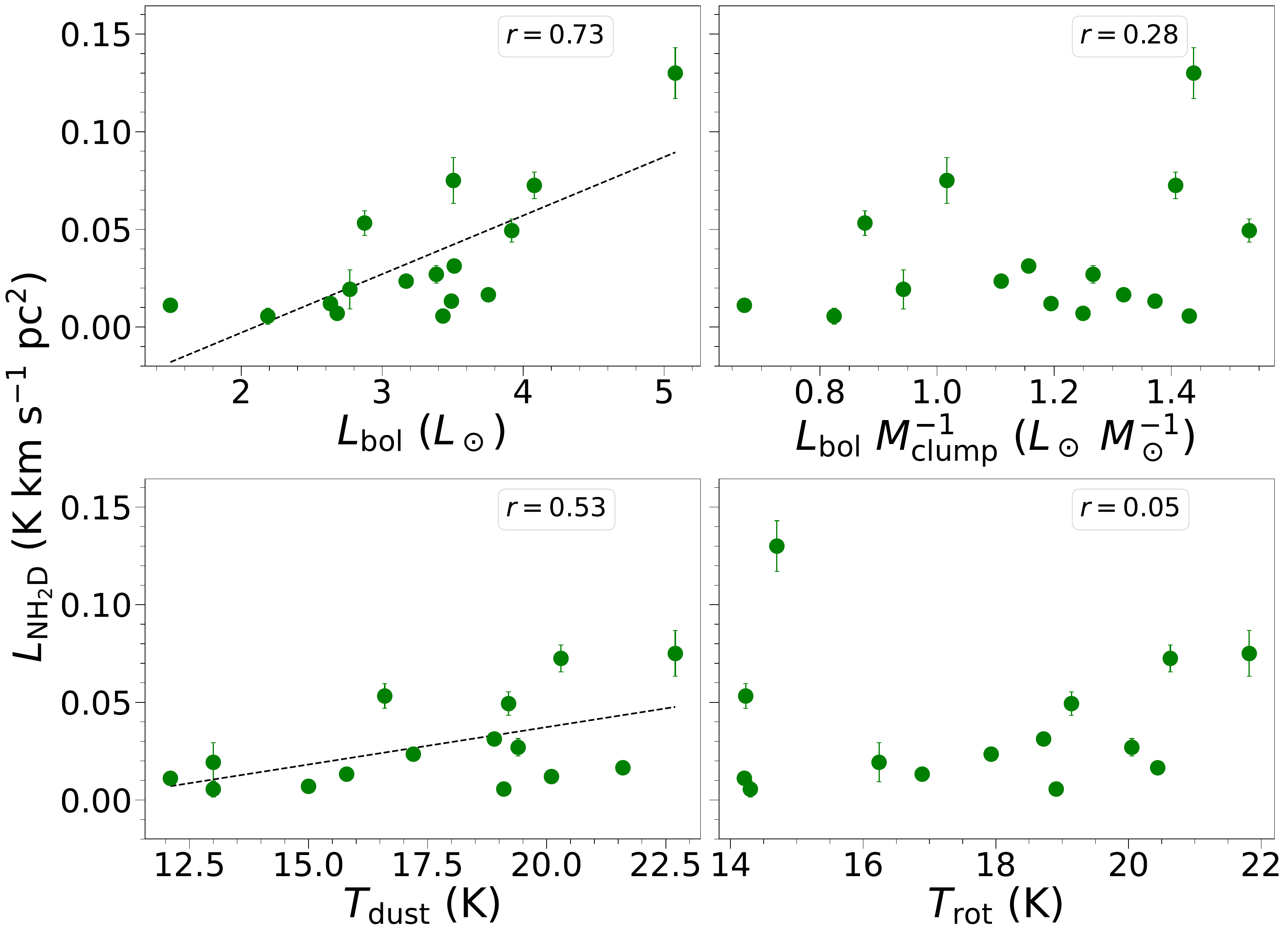}
\caption{Line luminosity of $\mathrm{o-NH_2D}$ against bolometric luminosity, luminosity-to-mass ratio, $T_\mathrm{dust}$, and $T_\mathrm{rot}$. The black dashed line represents a linear regression fit to the data.}
\label{fig: Tmbdv_vs_lum_and_L_to_M}
\end{figure*}

Here, D is the heliocentric distance in kpc (Table. \ref{tab:physical_parameters}), $\theta_{s}$ and $\theta_{beam}$ are the angular sizes of the source and the beam in arcsec, respectively, and $\int Tdv$ is the integrated intensity in $\mathrm{K }$ $\mathrm{ km}$ $\mathrm{s^{-1}}$. Here, distances to the sources were adopted from \citet{Urquhart_2022}. $\theta_{beam}$ is $\sim$19 arcseconds at the frequency of ortho-$\mathrm{NH_2D}$, and $\theta_{s}$ is unavailable for individual sources, based on the fig. (ref the NH2D intensity map), we assume a beam filling factor = 1, for these point sources.  
Figure \ref{fig: Tmbdv_vs_lum_and_L_to_M} shows $L\mathrm{(NH_2D)}$ as a function of bolometric luminosity, $L_\mathrm{{bol}}$, luminosity-to-mass ratio, $L_\mathrm{{bol}}/M$, ${T_\mathrm{dust}}$ (available only for 15 sources, see Tab.~\ref{tab:physical_parameters}), and $T_\mathrm{{rot}}$ (available for 14 sources; Tab. \ref{tab:physical_parameters}).

\section{$\mathrm{NH_2D}$ integrated intensity map}\label{Appendix B_NH2D_INTENSITY_MAP}
\begin{figure*}[ht!]
\centering
 \includegraphics[width=0.75\linewidth]{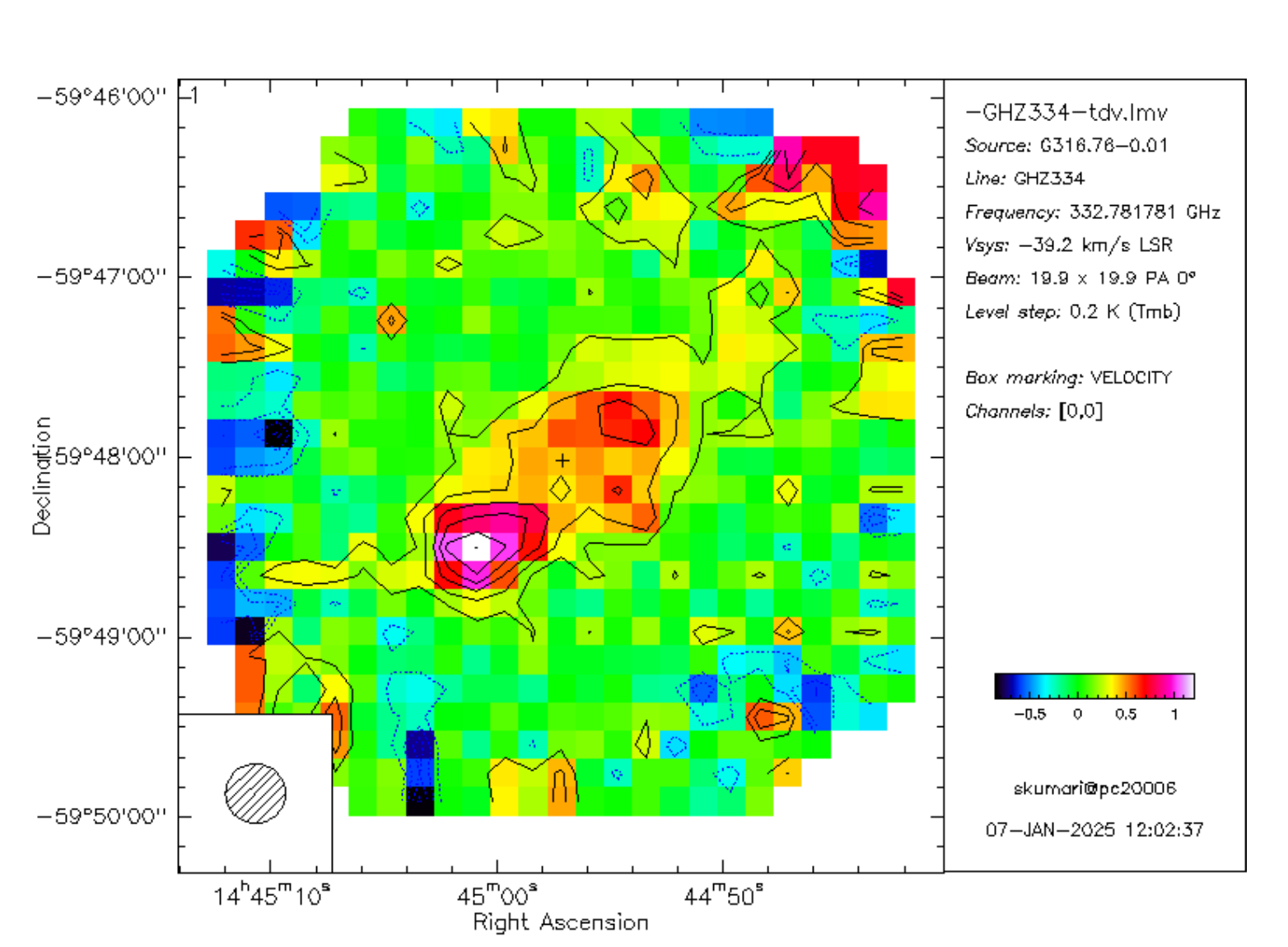}
\caption{$\mathrm{o-NH_2D}$ integrated intensity map of G316.76-0.01, with the beam size of the instrument at $\sim$333 GHz denoted in the bottom left.}
\label{fig: NH2D_intensity_map}
\end{figure*}

Integrated intensity maps can help investigate the spatial distribution of the emitting molecular species. The mapping data of ortho-$\mathrm{NH_2D}$ was observed using the APEX telescope, with the LAsMA345 receiver centered at 334 GHz, $\eta_\mathrm{mb}$ of 0.73. The integrated intensity map was created using the datacube method in CLASS software. The data file corrected for beam efficiency to go from $T\mathrm{_{A}^{*}}$ to $T\mathrm{_{mb}}$. The spectra around the $\mathrm{NH_2D}$ line was then extracted to calculate the integrated line intensity. A .lmv file was created to store the information of the map, and could be viewed in CLASS, as in shown in figure \ref{fig: NH2D_intensity_map}. Following the intensity map, the ortho- $\mathrm{NH_2D}$ emission appears to be well extended and completely fills the beam, therefore supporting our assumption of $\eta_\mathrm{ff}$ = 1 in the column density and line luminosity calculations.

\begin{table*}[htbp]
    \centering
    \small
    \caption{Line parameters and column densities for $\mathrm{NH_2D}$, $\mathrm{NHD_2}$ and $\mathrm{ND_3}$ at $\sim$333 GHz, $\sim$335 GHz, and $\sim$309 GHz for the complete sample.}
    \label{tab:line parameters and densities}
    \begin{tabular}{lcccccc}
        \toprule
        {$\mathrm{o-NH_2D}$}\\
        \midrule
        {Source Name} & $v_{\mathrm{LSR}}$ (km s$^{-1}$) & $\Delta v$ (km s$^{-1}$) & $\int T_\mathrm{mb} dv$ (K km s$^{-1}$) & $N_u$ ($10^{12}$ cm$^{-2}$) & $N_\mathrm{tot}$ ($10^{12}$ cm$^{-2}$) \\
        \midrule
        G012.50$-$00.22  & $36.19 \pm 0.07$  & $1.28 \pm 0.18$ & $0.09 \pm 0.04 $ & $2.5 \pm 1.1$   & $10.2 \pm 4.5$  \\
        G013.18+00.06  & $49.04 \pm 0.06$  & $1.91 \pm 0.18$ & $0.84 \pm 0.06$ & $22.2 \pm 1.6$  & $100.6 \pm 11.3$ \\
        G014.11$-$00.57  & $20.25 \pm 0.07$  & $1.75 \pm 0.27$ & $0.67 \pm 0.04$ & $17.9 \pm 1.0$  & $76.8 \pm 7.3$  \\
        G014.23$-$00.51  & $19.64 \pm 0.05$  & $1.45 \pm 0.10$ & $1.20 \pm 0.05$ & $31.7 \pm 1.3$  & $139.7 \pm 10.3$ \\
        G014.33$-$00.64  & $22.06 \pm 0.07$  & $3.31 \pm 0.20$ & $0.84 \pm 0.03$ & $22.2 \pm 0.8$  & $105.0 \pm 7.6$  \\
        G014.49$-$00.14  & $39.93 \pm 0.08$  & $1.80 \pm 0.09$ & $0.63 \pm 0.04$ & $16.9 \pm 1.2$  & $69.0 \pm 6.2$  \\
        G014.63$-$00.58  & $19.27 \pm 0.06$  & $1.80 \pm 0.16$ & $0.29 \pm 0.03$ & $7.6 \pm 1.0$   & $34.2 \pm 4.4$  \\
        G015.72$-$00.59  & $18.02 \pm 0.34$  & $1.47 \pm 0.14$ & $0.39 \pm 0.04$ & $10.4 \pm 1.0$  & $42.7 \pm 9.2$ \\
        G018.61$-$00.07  & $45.98 \pm 0.10$  & $1.75 \pm 0.22$ & $0.19 \pm 0.06$ & $5.1 \pm 1.5$   & $21.5 \pm 6.7$ \\
        G018.89$-$00.47  & $66.26 \pm 0.17$  & $3.52 \pm 0.39$ & $0.54 \pm 0.05$ & $14.2 \pm 1.3$  & $69.8 \pm 9.4$ \\
        G019.88$-$00.53  & $43.31 \pm 0.08$  & $2.88 \pm 0.21$ & $0.76 \pm 0.04$ & $20.2 \pm 1.1$  & $95.8 \pm 9.4$ \\
        G035.13$-$00.74  & $33.43 \pm 0.09$  & $2.67 \pm 0.29$ & $0.64 \pm 0.06$ & $16.9 \pm 1.7$  & $78.9 \pm 8.5$ \\
        G316.76$-$00.01  & $-38.90 \pm 0.06$ & $1.78 \pm 0.15$ & $0.57 \pm 0.03$ & $15.2 \pm 0.9$  & $68.3 \pm 6.5$  \\
        G351.57+00.76  & $-2.78 \pm 0.03$  & $1.08 \pm 0.08$ & $0.81 \pm 0.04$ & $21.5 \pm 1.1$  & $95.1 \pm 4.8$  \\
        G353.41$-$00.36  & $-16.91 \pm 0.10$ & $2.65 \pm 0.28$ & $1.55 \pm 0.09$ & $41.1 \pm 2.4$  & $169.5 \pm 27.9$ \\
        G354.94$-$00.54  & $-5.58 \pm 0.05$  & $1.29 \pm 0.16$ & $0.41 \pm 0.05$ & $10.8 \pm 1.3$  & $47.8 \pm 5.6$  \\
        G014.34$-$00.64          & $22.09 \pm 0.05$  & $1.57 \pm 0.14$ & $1.06 \pm 0.05$ & $28.0 \pm 1.3$  & $123.8 \pm 5.8$ \\
        \toprule
        {$\mathrm{p-NH_2D}$}\\
        \midrule
        G012.50$-$00.22  & $36.05 \pm 0.14$  & $0.91 \pm 0.45$ & $0.03 \pm 0.01$ & $0.8 \pm 0.2$   & $2.8 \pm 0.7$   \\
        G013.18+00.06  & $49.00 \pm 0.14$  & $1.59 \pm 0.32$ & $0.33 \pm 0.06$ & $9.3 \pm 1.6$   & $39.7 \pm 7.7$ \\
        G014.11$-$00.57  & $20.40 \pm 0.16$  & $2.68 \pm 0.35$ & $0.20 \pm 0.04$ & $5.6 \pm 1.1$   & $22.4 \pm 4.8$  \\
        G014.23$-$00.51  & $19.23 \pm 0.19$  & $3.43 \pm 0.51$ & $0.56 \pm 0.05$ & $15.9 \pm 1.5$  & $65.9 \pm 7.3$ \\
        G014.33$-$00.64  & $21.72 \pm 0.27$  & $4.00 \pm 0.00$ & $0.41 \pm 0.04$ & $11.6 \pm 1.0$  & $51.8 \pm 5.6$  \\
        G014.49$-$00.14  & $39.71 \pm 0.22$  & $3.72 \pm 0.66$ & $0.35 \pm 0.04$ & $9.8 \pm 1.2$   & $37.2 \pm 5.0$  \\
        G014.63$-$00.58  & $19.40 \pm 0.15$  & $1.61 \pm 0.28$ & $0.10 \pm 0.03$ & $2.9 \pm 0.8$   & $12.4 \pm 3.3$  \\
        G015.72$-$00.59  & $18.11 \pm 0.11$  & $1.18 \pm 0.31$ & $0.09 \pm 0.03$ & $2.5 \pm 0.9$   & $9.3 \pm 3.9$   \\
        G018.61$-$00.07  & $46.00 \pm 0.00$  & $2.87 \pm 0.83$ & $0.12 \pm 0.05$ & $3.3 \pm 1.4$   & $13.0 \pm 5.8$  \\
        G018.89$-$00.47  & $66.23 \pm 0.73$  & $5.62 \pm 1.24$ & $0.14 \pm 0.03$ & $4.1 \pm 1.0$   & $19.0 \pm 4.8$  \\
        G019.88$-$00.53  & $43.31 \pm 0.17$  & $2.36 \pm 0.42$ & $0.20 \pm 0.03$ & $5.8 \pm 1.0$   & $26.0 \pm 4.8$  \\
        G035.13$-$00.74  & $33.73 \pm 0.18$  & $2.19 \pm 0.33$ & $0.36 \pm 0.07$ & $10.3 \pm 1.9$  & $45.5 \pm 8.4$ \\
        G316.76$-$00.01  & $-39.27 \pm 0.27$ & $2.66 \pm 0.56$ & $0.17 \pm 0.03$ & $4.8 \pm 0.9$   & $20.3 \pm 4.2$  \\
        G351.57+00.76  & $-2.83 \pm 0.04$  & $0.71 \pm 0.10$ & $0.31 \pm 0.04$ & $8.7 \pm 1.2$   & $36.0 \pm 5.1$  \\
        G353.41$-$00.36  & $-16.93 \pm 0.23$ & $2.30 \pm 1.24$ & $0.73 \pm 0.09$ & $20.6 \pm 2.7$  & $78.9 \pm 15.9$ \\
        G354.94$-$00.54  & $-5.46 \pm 0.15$  & $1.18 \pm 0.40$ & $0.08 \pm 0.03$ & $2.2 \pm 0.9$   & $9.0 \pm 3.6$   \\
        G014.34$-$00.64          & $22.03 \pm 0.06$  & $1.33 \pm 0.15$ & $0.40 \pm 0.03$ & $11.4 \pm 0.9$  & $47.4 \pm 3.9$  \\
        \toprule
        {$\mathrm{o-NHD_2}$}\\
        \midrule
        G014.23$-$00.51 & $19.80 \pm 0.24$ & $2.66 \pm 0.46$ & $0.18 \pm 0.03$ & $3.1 \pm 0.5$  & $8.9 \pm 1.6$  \\
        G014.63$-$00.58 & $18.67 \pm 0.42$ & $3.18 \pm 0.94$ & $0.08 \pm 0.02$ & $1.4 \pm 0.4$  & $4.1 \pm 1.2$  \\
        G015.72$-$00.59 & $18.18 \pm 0.12$ & $1.57 \pm 0.27$ & $0.10 \pm 0.02$ & $1.8 \pm 0.4$  & $4.6 \pm 1.4$  \\
        G351.57+00.76   & $-2.88 \pm 0.08$ & $1.00 \pm 0.27$ & $0.16 \pm 0.03$ & $2.8 \pm 0.6$  & $8.0 \pm 1.7$  \\
        G014.34$-$00.64         & $21.85 \pm 0.08$ & $1.27 \pm 0.22$ & $0.15 \pm 0.02$ & $2.5 \pm 0.4$  & $7.2 \pm 1.1$  \\
        \toprule
        {$\mathrm{p-NHD_2}$}\\
        \midrule
        G015.72$-$00.59 & $18.19 \pm 0.19$ & $1.83 \pm 0.19$ & $0.05 \pm 0.02$ & $0.8 \pm 0.6$  & $4.3 \pm 3.4$  \\
        G351.57+00.76   & $-2.80 \pm 0.09$ & $1.06 \pm 0.30$ & $0.17 \pm 0.02$ & $2.5 \pm 0.8$  & $14.6 \pm 4.7$ \\
        G014.34$-$00.64          & $21.85 \pm 0.24$ & $1.15 \pm 0.10$ & $0.11 \pm 0.03$ & $1.7 \pm 0.7$  & $9.8 \pm 4.0$  \\
        \toprule
        {$\mathrm{m-ND_3}$}\\
        \midrule
        G014.34$-$00.64          & $21.68 \pm 0.063$ & $0.79 \pm 0.10$ & $0.041 \pm 0.016$ & $0.030 \pm 0.012$ & $0.191 \pm 0.076$ \\
        \bottomrule
    \end{tabular}
\end{table*}

\end{document}